\documentclass[10pt]{article}

\usepackage{bm}
\usepackage{fullpage}  
\usepackage{url}
\usepackage[numbers,square]{natbib}
\usepackage[ruled,linesnumbered]{algorithm2e}

\usepackage{multirow} 
\usepackage{hhline}  
\usepackage{verbatim}
\usepackage{graphicx}
\usepackage{amsmath,amssymb,amsfonts,graphicx,amsthm,mathtools,nicefrac}
\usepackage{lscape}
\usepackage{tikz}
\usetikzlibrary{arrows.meta}
\usepackage{authblk}
\usepackage{enumerate}
\usepackage{subcaption}
\usepackage{booktabs}
\usepackage{xcolor}

\usepackage{pifont}       
\usepackage{bbding}       
\usepackage{fontawesome}  

\allowdisplaybreaks
\newcommand\numberthis{\addtocounter{equation}{1}\tag{\theequation}}

\newtheorem{theorem}{Theorem}[section]
\newtheorem{assumption}{Assumption}[section]

\numberwithin{equation}{section}

\newtheorem{lemma}[theorem]{Lemma}
\newtheorem{corollary}[theorem]{Corollary}

\DeclareMathOperator*{\argmin}{arg\,min}
\DeclareMathOperator*{\argmax}{arg\,max}

\def\lab{\left|}

\def \lb{\left(}
\def \rb{\right)}

\newcommand{\matsnorm}[2]{\left\| #1\right\|_{{#2}}}

\newcommand{\twonorm}[1]{\ensuremath{\matsnorm{#1}{\footnotesize{2}}}}

\renewcommand{\Pr}[2][]{\mathbb{P}_{#1} \left\{ #2 \rule{0mm}{3mm}\right\}}

\newcommand{\E}[2][]{\mathbb{E}_{#1} \left\{ #2 \rule{0mm}{3mm}\right\}}

\def\R{\mathbb{R}}

\makeatletter
\@removefromreset{assumption}{section}   
\makeatother

\DeclareMathOperator{\St}{St}

\begin{document}

\title{Direction Recovery from Maximum-Intensity Indices of Random Projections}
\author[1]{Jinchi Chen}
\author[2]{Huiping Li}
\author[3]{An Liu}
\author[4]{Ke Wei}
\affil[1]{School of Mathematics, East China University of Science and Technology, Shanghai, China.}
\affil[2]{School of Mathematics, Hangzhou Normal University, Hangzhou, China.}
\affil[3]{College of Information Science and Electronic Engineering, Zhejiang University, Hangzhou, China.}
\affil[4]{School of Data Science, Fudan University, Shanghai, China.}

\maketitle

\begin{abstract}
This paper studies the recovery of a signal direction up to sign from
maximum-intensity indices of random projections. For each of $T$
independent Haar projections from $\mathbb R^d$ to $\mathbb R^p$,
the observation identifies only which of $n$ known codewords yields
the largest intensity. We bound the expected recovery error of
empirically consistent estimators and of global minimizers of the
softmax loss at a prescribed temperature. For sufficiently many rounds,
these bounds match a minimax lower bound up to logarithmic factors.
The rates are $d/T$ for codebooks with well-separated lines and
$n^{-1/(p-1)}d/T$ for suitably chosen Grassmannian best packings.
Averaging over random planar projections of the codebook yields an exact formula for the label disagreement probability, which is a concave function of the projective angle between the two signal directions. The upper
bounds use symmetrization and a count of disagreement patterns on
fixed designs, while the lower bound follows from a mutual information
bound and Fano's inequality.
\end{abstract}



\section{Introduction}

This paper studies signal recovery from random projections, each observed only through a maximum-intensity index. More precisely, let $h\in\mathbb R^d\setminus\{0\}$ be the unknown signal and let
$\mathcal V=\{v_1,\ldots,v_n\}\subset\mathbb S^{p-1}$ be a known
codebook. In round $t$, a known  matrix $Q_t\in\mathbb R^{d\times p}$
with orthonormal columns gives the coordinates $Q_t^\mathsf{T} h$ of the
signal in the selected subspace. Instead of observing these coordinates directly, we receive only the index of the codeword whose squared inner product with
$Q_t^\mathsf{T} h$ is largest,
\begin{align}
\label{pmi}
I_t=\argmax_{1\le j\le n}|\langle v_j,Q_t^\mathsf{T} h\rangle|^2,\quad t=1,\cdots, T.
\end{align}
Since $h$ and $c\cdot h$ produce the same indices for every nonzero real
scalar $c$, the observations determine neither the energy nor the sign
of $h$. It therefore suffices to consider $h\in\mathbb S^{d-1}$, with the goal
of recovering $h$ up to sign from the pairs $(Q_t,I_t)_{t=1}^T$.
Consider $T$ independent random designs $Q_1,\ldots,Q_T$. We address the following questions in this paper: 
\begin{quote}
\itshape
How accurately can the direction of $h$ be recovered?
How does the attainable accuracy depend on the number of observations
$T$, the ambient dimension $d$, and the geometry of the codebook
$\mathcal V$?
\end{quote}
\subsection{Where the problem arises}

The observation model in \eqref{pmi} arises in downlink channel estimation from
codebook-based precoding feedback in frequency-division duplex (FDD)
systems~\cite{3gpp38214v1620_codebook_pmi,chen2026gumbelsoftmax}. In each round, a base station transmits pilots along a set of beams.
A single-antenna user estimates the effective channel on those beams,
selects the codeword that gives the largest estimated channel power
gain, and reports its index, the \emph{precoding matrix indicator}
(PMI). When the channel is quasi-static over the feedback interval,
varying the pilot beams across rounds gives rise to the inverse problem
in \eqref{pmi}. Chen et al.~\cite{chen2026gumbelsoftmax} study channel recovery under a Gumbel--Softmax relaxation of the PMI rule, in which the selection probabilities depend smoothly on the codeword intensities. Under a local identifiability condition, they establish a bound of order
$d/T$ on the squared estimation error of the constrained maximum
likelihood estimator. In contrast, we study direction recovery  directly under the
 PMI rule in \eqref{pmi}, which reports only the index of
the codeword with the largest intensity in each round.

Note that although wireless channels are generally complex-valued, we focus here on the real-valued case for ease of exposition. A brief discussion of a possible extension to complex channels appears in the concluding section. We further assume that the channel is quasi-static over the $T$ feedback rounds, so that all PMI reports correspond to the same channel direction $h$. This approximation is appropriate, for example, for a low-mobility user when the time spanned by all $T$ rounds is short relative to the channel coherence time. The design in \eqref{pmi} is also open-loop: the matrices $Q_1,\ldots,Q_T$, whose columns specify the pilot beam directions,
are drawn independently from the Haar measure before the first PMI
report is received. An adaptive scheme that optimizes the next projection
matrix in response to each PMI report requires the base station to
complete the optimization before the next pilot transmission. This
can be computationally demanding when feedback rounds are only tens
of milliseconds apart. An open-loop design is therefore a reasonable
modeling choice and allows us to isolate the information-theoretic
bottleneck created by index-only feedback.

\subsection{Related work}

\paragraph{Phase retrieval from intensity measurements.} Suppose that, in addition to the index $I_t$, we observe the maximum
intensity $|\langle Q_t v_{I_t},h\rangle|^2$.
Since the sensing vectors $a_t=Q_t v_{I_t}$ are given, recovering $h$
from these intensities is an instance of phase retrieval. In general, phase retrieval seeks to determine a signal up to a global
phase from a set of magnitude measurements, which arises in many applications such as
 in X-ray crystallography, coherent diffraction
imaging, and astronomy. For surveys of phase retrieval, see Shechtman et al.%
~\cite{shechtman2015phase} on optical imaging and Fannjiang and
Strohmer~\cite{fannjiang2020numerics} on mathematical models and
reconstruction algorithms. PhaseLift formulates phase retrieval as a semidefinite program for the rank-one matrix $hh^*$~\cite{candes2013phaselift}. For independent
Gaussian sensing vectors, $O(d)$ intensity measurements suffice for
exact recovery with high probability~\cite{candes2014solving}. For
random coded diffraction patterns (CDPs), Cand\`es
et al.~\cite{RefWorks:RefID:21candes2015phase11} establish an upper
bound of $O(d\log^4 d)$ on the number of intensity measurements
required for exact recovery, and Gross et al.~\cite{GROSS201737}
improve this bound to $O(d\log^2 d)$.  Nonconvex methods, such as alternating minimization, Wirtinger flow, and amplitude flow, operate directly on the signal space~\cite{altmin_netrapalli2013phase,candes2015phase,wang2018taf}. With suitable initialization, truncated Wirtinger flow and truncated amplitude flow achieve linear convergence from $O(d)$ real random Gaussian measurements~\cite{TWF_chen2015,wang2018taf}, while for CDPs, variants of these methods require $O(d\log^2 d)$ and $O(d\log d)$ measurements, respectively, at fixed accuracy~\cite{RefWorks:RefID:41-li2022sampling,li2025truncated}.

The geometry of the nonconvex objective has also been characterized. Sun, Qu, and Wright~\cite{sun2018geometric} show that, with high
probability, the standard intensity least-squares loss has no spurious
local minima and every saddle point has a direction of negative
curvature when $T \gtrsim d\log^3 d$ independent complex Gaussian
measurements are available. Cai et al.~\cite[Remark~3]{Cai_2023}
improve the sample complexity to $T \gtrsim d\log d$.
For real random Gaussian measurements, the optimal sampling order
$T\gtrsim d$ suffices for a modified intensity loss and a smoothed amplitude
loss~\cite{8918236,CAI202260} to have the same 
landscape properties. For the standard
least-squares loss in the real Gaussian model, Chen et al.%
~\cite{chen2019gradient} prove that gradient descent from a random
initialization converges to the target signal up to sign when the number
of measurements is $T\gtrsim d\operatorname{poly}(\log T)$. For sparse phase retrieval,  approaches exploiting sparse structures in either the signal space or lifted matrix domain can achieve sample complexity bounds that depend essentially on the support size and scale only logarithmically with $d$~\cite{ohlsson2012cprl,XIAXU9381647,cai2016optimal,wang2017sparse,jagatap2019sample,cai2022sparse,cai2024a,xu2024subspace,XIA10401236}.

\paragraph{One-bit phase retrieval.} In threshold-based one-bit phase retrieval, each bit records whether a phaseless measurement exceeds a known threshold.
Mukherjee and Seelamantula~\cite{mukherjee2018binary} compare each
intensity $|\langle a_t,h\rangle|^2$ with a fixed positive threshold
and estimate $h$ by penalizing violations of the observed inequalities.
Eamaz et al.~\cite{eamaz2022onebit} allow the amplitude threshold to
vary across measurements and use randomized Kaczmarz iterations to
solve the resulting linear inequalities in $hh^*$. For independent
standard Gaussian vectors $a_t\in\mathbb R^d$ and a fixed amplitude
threshold $\tau>0$, Chen and Yuan~\cite{chen2026onebit} establish a
uniform recovery guarantee from the bits
$\operatorname{sign}(|\langle a_t,h\rangle|-\tau)$. On a fixed
annulus $0<\alpha\leq\|h\|_2\leq\beta$, Hamming distance minimization
achieves, with high probability, a uniform Euclidean error up to sign
of order $(d/T)\log(T/d)$ for $T\gtrsim d$. Their worst-case lower
bound is of order $d/T$.
Alternatively, Mroueh and Rosasco~\cite{mroueh2013quantization}
study a one-bit model in which a fresh pair of independent 
Gaussian probes is drawn in each round. The observed bit indicates
which probe yields the larger intensity. For any fixed accuracy,
their spectral estimator recovers the normalized signal up to a
global phase from $O(d\log d)$ noiseless comparisons with high
probability.
Note that when $n=2$, the index in \eqref{pmi} encodes the same pairwise
intensity comparison but under a different sensing design. More precisely, here a single random isometry $Q_t$ maps the two fixed codewords
to the probes $Q_t v_1$ and $Q_t v_2$, so the two probes are 
dependent, with unit norms and fixed inner product
$\langle v_1,v_2\rangle$.

\paragraph{Random tessellations.}
Plan and Vershynin~\cite{plan2014tessellations} study the binary
embedding $x\mapsto\operatorname{sign}(Ax)$ induced by $T$ independent
random hyperplanes. For a set $K\subseteq\mathbb S^{d-1}$ with Gaussian width $w(K)$,
they show that if $T\gtrsim \delta^{-6}w(K)^2$, then with high
probability the fraction of hyperplanes separating $x$ and $y$
differs from $\arccos\langle x,y\rangle/\pi$ by at most $\delta$
simultaneously for all $x,y\in K$. Mroueh and Rosasco~\cite{mroueh2013qary}
consider a $q$-ary encoding in which each Gaussian projection in
$\mathbb R^{q-1}$ is assigned to the nearest vertex of a regular
simplex with $q$ vertices. For a fixed unit signal in a feasible
set $K$, they bound the expected squared Euclidean error of their
decoder by $O(w(K)/\sqrt{T\log q})$ from $T$ independent projections.
In the context of nearest-neighbor search,
Laarhoven~\cite{laarhoven2020polytopes} analyzes the probability
that two inputs receive the same codeword label under a common
Gaussian projection. In contrast, each index identifies the
codeword line closest in angle to $Q_t^\mathsf{T}h$ in \eqref{pmi}. Moreover, our goal is
to recover the unknown direction $h$ up to sign from the indices
observed under $T$ independent Haar designs. 

\subsection{Main contributions}
For a design $Q$ and a unit vector $x$, let $i_Q(x)$ denote the
index selected by \eqref{pmi}, i.e.,
\begin{align*}
   i_Q(x)=\argmax_{1\leq j\leq n}
   \bigl|\langle v_j,Q^\mathsf{T}x\rangle\bigr|^2.
   \numberthis\label{eq:iQx}
\end{align*}
Throughout the paper, ties are resolved by selecting the smallest
maximizing index.
Thus, one has $I_t=i_{Q_t}(h)$. For two unit vectors $x$ and $y$, define their projective angle by
\begin{align*}
   \theta(x,y)
   := \arccos \left(
      {|\langle x,y\rangle|}
   \right),\numberthis\label{eq:angle}
\end{align*}
and their distance up to sign  by
\begin{align*}
   d_\pm(x,y)
   := \min\{\|x-y\|_2,\|x+y\|_2\}.\numberthis\label{eq:dist}
\end{align*}
We assume that the designs are independent and Haar distributed. The main contributions of this paper are summarized as follows:
\begin{itemize}
 \item \textbf{Geometry of label disagreement.}
For a fixed codebook, we derive an exact expression for
$\mathbb P_Q\{i_Q(x)\ne i_Q(h)\}$ as a function of the projective
angle $\theta(x,h)$, see Theorem~\ref{thm:label-disagreement}. The key step is to project the symmetrized codebook onto a random plane. In this plane, the winning index is constant on each of a collection of angular intervals, whose lengths determine the probability that a rotation through angle $\theta$ changes the winning index. 

\item \textbf{Recovery guarantees and a minimax lower bound.}
Theorem~\ref{thm:consistency-radius} gives a high-probability bound on the radius of the consistent set for each fixed $h$ and bounds the worst-case expected error of every consistent estimator by $d/T$ up to a logarithmic factor. Moreover, with a suitable temperature, every global minimizer of the softmax loss attains the same bound (Theorem~\ref{thm:softmax-recovery}).
To control the violation probability uniformly over candidate directions, we use an independent  sample and Rademacher symmetrization to reduce the problem to counting the
distinct disagreement patterns that arise on a fixed set of designs.
For the lower bound, we use the disagreement probability between nearby directions to bound the mutual information between the observed data and the index of the true direction in a local packing. Fano's inequality then yields a minimax lower
bound that matches the $d/T$ dependence up to logarithmic factors for codebooks with well-separated lines
(Theorem~\ref{thm:minimax-information-lower}).

\item \textbf{Recovery bounds for dense codebooks.}
When the codeword lines cover all directions in $\mathbb R^p$ uniformly well, the general $d/T$ upper bound improves to $\rho\cdot d/T$ up to logarithmic factors, where $\rho$ is the angular
covering radius. Under the sample size conditions of
Theorem~\ref{thm:covering-radius-recovery}, this sharper bound holds with high probability for every consistent direction and every softmax global minimizer at the chosen temperature. For fixed $p$
and sufficiently large $T$, there exists a Grassmannian best packing of $n$ lines for which both estimators attain the minimax rate $n^{-1/(p-1)}d/T$ up to logarithmic factors (Corollary~\ref{cor:best-packing-risk}). The key geometric fact underlying the analysis is that, with constant probability, two lines retain at least a fixed fraction of their original angle after Haar projection, so a
sufficiently fine codebook can distinguish their projections.

\end{itemize}

The rest of this paper is organized as  follows. The main results are presented in Section~\ref{sec:main-results}, and their proofs are given in Sections~\ref{sec:proof:main01}, \ref{sec:proof:main02}, and \ref{sec:proof:main03}. The paper is concluded with future directions in Section~\ref{sec:conclusion}.

\section{Main results}
\label{sec:main-results}

\begin{assumption}
\label{ass:random-design}
The dimensions satisfy $2\le p\le d$. The $T$ designs $Q_1,\ldots,Q_T$ are independent and identically distributed according to the Haar probability measure on the Stiefel manifold
\begin{align*}
	\St(d,p)=\{Q\in\mathbb R^{d\times p}:Q^\mathsf{T} Q=I_p\}.
\end{align*}
\end{assumption}

\begin{assumption}
\label{ass:codebook}
The known deterministic codebook $\mathcal V=\{v_1,\ldots,v_n\}\subset\mathbb S^{p-1}$ contains $n\ge2$ codewords, and its coherence satisfies
\begin{align*}
  \mu:=\max_{i\ne j}|v_i^\mathsf{T} v_j|\le\mu_0
\end{align*}
for some $\mu_0\in[0,1)$.
\end{assumption}

With $i_Q(x)$ as defined in \eqref{eq:iQx}, the data from $T$ rounds are
\[\mathcal{D}_T = (Q_t,I_t)_{t=1}^T, \quad I_t = i_{Q_t}(h).
\]
Since the indices are invariant under nonzero rescaling of $h$,
we assume $h\in\mathbb S^{d-1}$ is fixed and seek to recover it up to sign from $\mathcal{D}_T$.

\subsection{Geometry of label disagreement}\label{sec:main01}
Recall the definitions of $\theta$ and $d_\pm$ in \eqref{eq:angle}
and \eqref{eq:dist}, respectively. For $x,h\in\mathbb S^{d-1}$, it is easy to see that 
\[
d_\pm(x,h)
=\sqrt{2-2|\langle x,h\rangle|}
=2\sin\bigl(\theta(x,h)/2\bigr)
\leq \theta(x,h).
\]
The following result relates 
the \emph{label disagreement probability}
 (i.e., the probability that $x$ and $h$
yield different indices under the same Haar-distributed design $Q$)
\[
q(x,h):=\mathbb P_Q\{i_Q(x)\ne i_Q(h)\}
\]
to the projective angle $\theta(x,h)$.

\begin{theorem}[Label disagreement and projective angle]
\label{thm:label-disagreement}
Suppose that Assumptions~\ref{ass:random-design}
and~\ref{ass:codebook} hold. The label disagreement probability
depends on $x$ and $h$ only through their projective angle. More
precisely, there exists a continuous, nondecreasing, concave function
$f:[0,\pi/2]\to[0,1]$ with $f(0)=0$ such that
\[
   q(x,h)=f\bigl(\theta(x,h)\bigr)
   \qquad\text{for all }x,h\in\mathbb S^{d-1}.
\]
\begin{itemize}\item 
Let $U=[Z\;W]$, where $(Z,W)$ is a Haar-distributed orthonormal pair
in $\mathbb R^d$, and write
$\bar v_j=\binom{v_j}{\mathbf 0_{d-p}}\in\mathbb R^d$.
For the projected codebook $\{U^\mathsf T\bar v_j\}_{j=1}^n$,
$f(\theta)$ is the expected fraction of planar directions for which
a rotation through $\theta$ changes the winning label. An explicit
formula is given in~\eqref{eq:explicit-formula}.
\item 
Let $\kappa$ denote the expected number of antipodal vertex pairs of
the projected polygon
\[
   P_U:=\operatorname{conv}
   \{\pm U^\mathsf T\bar v_j:1\le j\le n\}.
\]
Then $2\le\kappa\le n$, and for all $x,h\in\mathbb S^{d-1}$,
\[
   \frac{\theta(x,h)}{\pi}
   \le q(x,h)
   \le \min\left\{1,\frac{\kappa\,\theta(x,h)}{\pi}\right\}.
\]
\end{itemize}
\end{theorem}

The proof of this theorem proceeds in three steps. First, for a fixed planar
codebook, the winning index is constant on angular intervals.
Their lengths give the exact fraction of angles for which a rotation through $\theta$ changes the index. Second, we project the codewords $\bar v_j$ onto the plane spanned by $Z$ and $W$ and apply the planar formula to their coordinates $U^\mathsf{T}\bar v_j$. By the rotational invariance of the Haar distribution, averaging the resulting fraction over $(Z,W)$ gives the label disagreement probability, which is concave in $\theta$. The resulting formula immediately gives the upper bound. Finally, we show that two orthogonal directions
receive different labels with probability at least $1/2$. Since the
disagreement probability vanishes at $\theta=0$, concavity gives
the lower bound $\theta/\pi$ throughout $[0,\pi/2]$.
The full proof appears in Section~\ref{sec:proof:thm:label-disagreement}.

The following lemma gives a sharper upper bound on $\kappa$ when the codeword lines are well separated, and the proof is provided in Section~\ref{sec:proof:lem:kappa-bounds}.

\begin{lemma}[Bounds on $\kappa$]
\label{lem:kappa-bounds}
Let $\kappa$ be as in Theorem~\ref{thm:label-disagreement}, and
suppose that the codebook satisfies Assumption~2 with coherence
bound $\mu_0<1$. For $g\sim\mathcal N(0,I_p)$, define the Gaussian
width of the symmetrized codebook by
\[
   w:=\mathbb E\max_{1\leq j\leq n}|\langle g,v_j\rangle|.
\]
Then
\[
   2\leq\kappa\leq
   \min \Big\{n,\sqrt{\frac{\pi}{1-\mu_0}}\,w\Big\}\leq
   \min \Big\{
      n,\,
      \sqrt{\frac{\pi\min\{p,\,2\log(2n)\}}{1-\mu_0}}
   \Big\}.
\]
\end{lemma}
\subsection{Recovery guarantees and a minimax lower bound}\label{sec:main02}

Given the observations $\mathcal D_T$, define the set of directions
consistent with all observed labels by
	\begin{align*}
		C_T(h):=\{x\in\mathbb S^{d-1}: i_{Q_t}(x)=I_t=i_{Q_t}(h) \text{ for all } t=1,\ldots,T\}.
	\end{align*}
	The following theorem bounds, with high probability, the distance
from every direction in $C_T(h)$ to the true direction up to sign.

\begin{theorem}[Radius of consistent set and estimation error]
\label{thm:consistency-radius}
Suppose that Assumptions~\ref{ass:random-design} and~\ref{ass:codebook} hold. For every fixed $h\in\mathbb S^{d-1}$ and every $\delta\in(0,1)$, with probability at least $1-\delta$,
\begin{align*}
  \sup_{x\in C_T(h)}d_\pm(x,h)
  \le\min\Big\{\sqrt2,~\frac CT\Big[d\log \left(e\Big(1+\frac{Tn}{d}\right)\Big)+\log\frac2\delta\Big]\Big\}.
\end{align*}
Let $\widehat h_c=\widehat h_c(\mathcal D_T)$ be a measurable,
empirically consistent estimator, i.e.,
$\widehat h_c\in C_T(h)$ almost surely. Then, 
\begin{align*}
 \E[h]{d_\pm(\widehat h_c,h)}
  \le\min\Big\{\sqrt2,\frac{Cd}{T}\log \Big(e\Big(1+\frac{Tn}{d}\Big)\Big)\Big\}.
\end{align*}
\end{theorem}
By the lower bound in Theorem~\ref{thm:label-disagreement},
$d_\pm(x,h)\le\theta(x,h)\le\pi q(x,h)$. Thus, to bound the radius
of $C_T(h)$, it suffices to bound $q(x,h)$ for all $x\in C_T(h)$. Since $\sum_{t=1}^T
     \mathbf{1}\{i_{Q_t}(x)\ne i_{Q_t}(h)\}=0$ when $x\in C_T(h)$, 
the key is to bound the probability of the violation event for a suitable $\varepsilon>0$:
\[
   E_\varepsilon
   =\Big\{\exists\,x\in\mathbb S^{d-1}:
     q(x,h)>
     \frac{4}{T}\sum_{t=1}^T
     \mathbf{1}\{i_{Q_t}(x)\ne i_{Q_t}(h)\}+\varepsilon\Big\}.
\]
We then bound $\mathbb P(E_\varepsilon)$ via a standard symmetrization
argument, which pairs the observed designs with an independent sample of
$T$ designs and uses Rademacher signs to swap the designs within each
pair at random. Conditional on the pooled sample, the problem reduces
to counting the distinct disagreement patterns that $x$ can realize
on these $2T$ fixed designs. The symmetrization argument is given in Section~\ref{sec:symmetrization}, and the proof of Theorem~\ref{thm:consistency-radius} is completed in Section~\ref{sec:proof:thm:consistency-radius}.

Theorem~\ref{thm:consistency-radius} gives a recovery bound for
empirically consistent estimators. We next study whether minimizing
a smooth loss yields the same recovery rate. Inspired by
Chen et al.~\cite{chen2026gumbelsoftmax}, we consider a smooth loss by
approximating the hard selection indicator $\mathbf{1}\{i_Q(x)=j\}$
with the softmax weight assigned to codeword $j$. More precisely,  for a temperature parameter $\tau>0$, $Q\in\St(d,p)$ and $x\in\mathbb S^{d-1}$, define the softmax weights
\begin{align*}
	p_{\tau,j}(Q,x)
	:=\frac{\exp\bigl((v_j^\mathsf{T} Q^\mathsf{T} x)^2/\tau\bigr)}
	{\sum_{k=1}^n\exp\bigl((v_k^\mathsf{T} Q^\mathsf{T} x)^2/\tau\bigr)},
	\quad j=1,\ldots,n.
\end{align*}
The empirical softmax loss and the associated estimator are given by
\begin{align*}
	\widehat h_{\mathrm{soft}}  \in \argmin_{x\in \mathbb{S}^{d-1}} \Big\{ L_{\tau,T}(x) := -\frac{1}{T}\sum_{t=1}^T\log p_{\tau,I_t}(Q_t,x)\Big\}.
\end{align*}

\begin{theorem}[Recovery bounds for  softmax estimator]
\label{thm:softmax-recovery}
Suppose that Assumptions~\ref{ass:random-design} and~\ref{ass:codebook}
hold. There exists an absolute constant $C>0$ such that, for every
deterministic $\tau>0$, every fixed $h\in\mathbb{S}^{d-1}$ and every
$\delta\in(0,1)$, with probability at least $1-\delta$,
\begin{align*}
  d_{\pm}(\widehat h_{\mathrm{soft}},h)
  \le\min\Big\{\sqrt2,\,
    \frac{C n^2\sqrt{d\tau}}{(1-\mu_0^2)^{1/4}}
    +\frac CT\Big[
      d\log\Big(e\Big(1+\frac{Tn}{d}\Big)\Big)
      +\log(en)\log\frac4\delta
    \Big]\Big\}.
\end{align*}
For every deterministic $\tau>0$, any measurable global minimizer also satisfies
\begin{align*}
 \E[h]{d_\pm(\widehat h_{\mathrm{soft}},h)}
  \le\min\Big\{\sqrt2,\frac{Cn^2\sqrt{d\tau}}{(1-\mu_0^2)^{1/4}}
    +\frac{Cd}{T}\log \Big(e\Big(1+\frac{Tn}{d}\Big)\Big)\Big\}.
\end{align*}
In particular, the choice
\begin{equation}
   \tau=\frac{d\sqrt{1-\mu_0^2}}{n^4T^2}
   \label{eq:comparison-temperature}
\end{equation}
yields
\[
   \E[h]{d_\pm(\widehat h_{\mathrm{soft}},h)}
   \le \min\Big\{\sqrt{2},\,
      \frac{Cd}{T}\log\Big(e\Big(1+\frac{Tn}{d}\Big)\Big)
   \Big\}.
\]
\end{theorem}

As in the proof of Theorem~\ref{thm:consistency-radius}, we first
control the probability that some candidate direction has a large
disagreement probability despite a small empirical label error.
Since each incorrectly predicted label incurs a loss of at least
$\log 2$, global optimality bounds the empirical label error by
\(
   {L_{\tau,T}(\widehat h_{\mathrm{soft}})}/{\log 2}
   \le {L_{\tau,T}(h)}/{\log 2}.
\)
The remaining step is to bound the loss at $h$ using the gaps between
the winning intensity and the competing intensities. The full proof
can be found in Section~\ref{sec:proof:thm:softmax-recovery}.

To determine whether any estimator can improve on the $d/T$ dependence
in Theorems~\ref{thm:consistency-radius} and~\ref{thm:softmax-recovery},
we consider the minimax risk for the fixed codebook $\mathcal V$,
\[
   \mathcal R_T
   :=\inf_{\widehat h}\sup_{h\in\mathbb S^{d-1}}
     \E[h]{d_\pm(\widehat h(\mathcal D_T),h)},
\]
where the infimum is over all measurable estimators taking values in
$\mathbb S^{d-1}$. The following theorem shows that, when $T\ge d-1$
and the minimum projective angle between distinct codeword lines is
bounded away from zero, the $d/T$ dependence is optimal up to
logarithmic factors.

\begin{theorem}[Minimax lower bound]
\label{thm:minimax-information-lower}
Under Assumptions~\ref{ass:random-design} and~\ref{ass:codebook}, for every $T\ge d-1$,
\begin{align*}
\mathcal R_T\ge \frac{d}{6400\,\kappa T\log(enT/d)}. 
\end{align*}
Lemma~\ref{lem:kappa-bounds} then gives
\begin{align*}
\mathcal R_T\ge
\frac{d\sqrt{1-\mu_0}}
     {6400\,T
      \sqrt{\pi\min\{p,\,2\log(2n)\}}\,
      \log(enT/d)}. \numberthis\label{eq:minimax-lower}
\end{align*}

\end{theorem}

The proof uses a standard local packing argument based on Fano's inequality. Let $J$ index a direction chosen uniformly from the packing.
The main step is to bound the mutual information $\mathsf I(J;\mathcal D_T)$
between this index and the observations. It can be shown that $\mathsf I(J;\mathcal D_T)\le T H(I_1\mid Q_1)$.
To bound the conditional entropy of a single label, we use
Theorem~\ref{thm:label-disagreement} to estimate the probability that the chosen direction and the center of the packing receive different labels under the same design. The details of the proof are presented in
Section~\ref{sec:proof:thm:minimax-information-lower}.

\subsection{Recovery bounds for dense codebooks}\label{sec:main03}

The preceding recovery bounds hold for every codebook satisfying Assumption~\ref{ass:codebook}. A codebook that covers the directions in $\mathbb R^p$ uniformly well provides finer angular resolution which enables us to improve the recovery bound. To this end, define the projective covering radius as
\[
   \rho:=\max_{u\in\mathbb S^{p-1}}\min_{1\le j\le n}
   \arccos|\langle u,v_j\rangle|.
\]
The following lemma shows how this angular resolution affects the probability that a single random design distinguishes two signal directions.

\begin{lemma}[Label disagreement and covering radius]
\label{lem:covering-radius-disagreement}
Suppose that Assumptions~\ref{ass:random-design}
and~\ref{ass:codebook} hold. Then, for every
$C_0>\pi\sqrt{128}$ and all $x,h\in\mathbb S^{d-1}$,
\[
   q(x,h)\ge \frac{1}{8}
   \min\Big\{\frac{\theta(x,h)}{C_0\rho},\,1\Big\}.
\]
\end{lemma}

The proof combines the fact that a Haar projection retains at least a constant fraction of the projective angle with constant probability
with the monotonicity and concavity of $f$ from
Theorem~\ref{thm:label-disagreement}. The details are given in Section~\ref{sec:proof:lem:covering-radius-disagreement}. Sharper recovery bounds for codebooks with
small covering radius $\rho$ can be obtained from this lemma. The proof of the following theorem appears in Section~\ref{sec:proof:thm:covering-radius-recovery}.

\begin{theorem}
\label{thm:covering-radius-recovery}
Suppose that Assumptions~\ref{ass:random-design} and~\ref{ass:codebook} hold. There exist absolute constants $C_0,C_1>0$ such that, for every
fixed $h\in\mathbb S^{d-1}$ and every $\delta\in(0,1)$, each of the following bounds holds with probability at least $1-\delta$:
\begin{enumerate}
\item[\textup{(i)}] If $T\ge C_0[d\log(en)+\log(2/\delta)]$, then
\begin{align*}
  \sup_{x\in C_T(h)}d_\pm(x,h)
  \le \frac{C_1\rho}{T}\Big[d\log \Big(e\Big(1+\frac{Tn}{d}\Big)\Big)+\log\frac{2}{\delta}\Big].
\end{align*}
\item[\textup{(ii)}] Choose $\tau=d\sqrt{1-\mu_0^2}/(n^4T^2)$ as in \eqref{eq:comparison-temperature}. If $T\ge C_0\log(en)[d+\log(4/\delta)]$, then
\begin{align*}
  d_\pm(\widehat h_{\mathrm{soft}},h)
  \le \frac{C_1\rho}{T}\Big[d\log \Big(e\Big(1+\frac{Tn}{d}\Big)\Big)+\log(en)\log\frac{4}{\delta}\Big].
\end{align*}
\end{enumerate}
For $\widehat h=\widehat h_{\rm c}$ or $\widehat h_{\rm soft}$,
suppose that the sample size condition in {\rm (i)} or {\rm (ii)},
respectively, holds with $\delta=\rho d/T$. Then
\[
  \E[h]{d_\pm(\widehat h,h)}
   \le \frac{C\rho d}{T}
   \log\Big(e\Big(1+\frac{Tn}{d}\Big)\Big).
\]
\end{theorem}

Lastly, we apply this result to Grassmannian best packings, which maximize the minimum projective angle among configurations of $n$ lines in $\mathbb R^p$~\cite{conway1996packing}. It is shown that there exists a codebook formed from a Grassmannian best packing for which the expected-error upper bound and the minimax lower bound are both of order $n^{-1/(p-1)}d/T$ up to logarithmic factors. See Section~\ref{sec:proof:cor:best-packing-risk} for the proof.

\begin{corollary}[Recovery bounds for Grassmannian codebooks]
\label{cor:best-packing-risk}
Suppose that $p,n\ge2$ and that Assumption~\ref{ass:random-design} holds. There
exists a codebook $\mathcal V=\{v_1,\ldots,v_n\}$ formed by choosing
one unit representative from each line of a Grassmannian best packing
in $\mathbb R^p$ such that, whenever
\[
   T\ge C_0\log(en)\bigl[d+\log(4Tn^{1/(p-1)})\bigr],
\]
one has
\[
   \frac{c\,n^{-1/(p-1)}d}{T\sqrt{\min\{p,\,\log(2n)\}}\,\log(enT/d)}
   \le \sup_{h\in\mathbb S^{d-1}}\E[h]{d_\pm(\widehat h,h)}
   \le \frac{C\,n^{-1/(p-1)}d}{T}
       \log\Big(e\Big(1+\frac{Tn}{d}\Big)\Big).
\]
Here \(\widehat h\) is any measurable empirically consistent estimator or any measurable global minimizer of the softmax loss at the temperature in \eqref{eq:comparison-temperature}, with \(\mu_0\) equal to the coherence of \(\mathcal V\). The lower bound holds for every measurable estimator, and the constants \(c,C,C_0>0\) are absolute.

\end{corollary}

\section{Proofs for Section~\ref{sec:main01}}
\label{sec:proof:main01}


\subsection{Label disagreement under planar rotations}
\begin{lemma}\label{lem:projected-label-intervals}
Assume $\{b_1,\ldots,b_n\}$ span $\mathbb R^2$, and let $P=\operatorname{conv}\{\pm b_1,\ldots,\pm b_n\}$. Denote by $2K$ the number of vertices of $P$. For each angle $\varphi\in\mathbb R$, let $j(\varphi)$ be the smallest index maximizing $|b_i^\mathsf{T}(\cos\varphi,\sin\varphi)^\mathsf{T}|$. For each fixed rotation angle $\theta\in[0,\pi/2]$, define the disagreement fraction $q(\theta)$ by
\begin{align*}
  q(\theta)=\frac{1}{\pi}\bigl|\{\varphi\in[0,\pi):j(\varphi)\ne j(\varphi+\theta)\}\bigr|,
\end{align*}
where $|\cdot|$ denotes Lebesgue length. Since \(j(\varphi+\pi)=j(\varphi)\), we regard angles modulo \(\pi\) and write \(\mathbb R/\pi\mathbb Z\) for the resulting circle.
\begin{itemize}
\item[\textup{(i)}] The circle $\mathbb R/\pi\mathbb Z$ is the union of $K$ closed arcs
$I_1,\ldots,I_K$ with disjoint interiors, one for each pair of
opposite vertices of $P$. The label $j$ is constant on the interior of each arc, and it takes different values on the interiors of different arcs. With $\ell_k=|I_k|$, we have $0<\ell_k<\pi$, $\sum_{k=1}^K\ell_k=\pi$, and $2\le K\le n$.
\item[\textup{(ii)}] For every $0\le\theta\le\pi/2$,
\begin{align*}
  q(\theta)=\frac{1}{\pi}\sum_{k=1}^K\min\{\theta,\ell_k,\pi-\ell_k\}.
\end{align*}
\item[\textup{(iii)}] The function $q$ is continuous, nondecreasing, and concave on $[0,\pi/2]$, with $q(0)=0$. For every $0\le\theta\le\pi/2$,
\begin{align*}
  \frac{2\theta}{\pi}q(\pi/2)\le q(\theta)\le\frac{K\theta}{\pi}.
\end{align*}
\end{itemize}
\end{lemma}

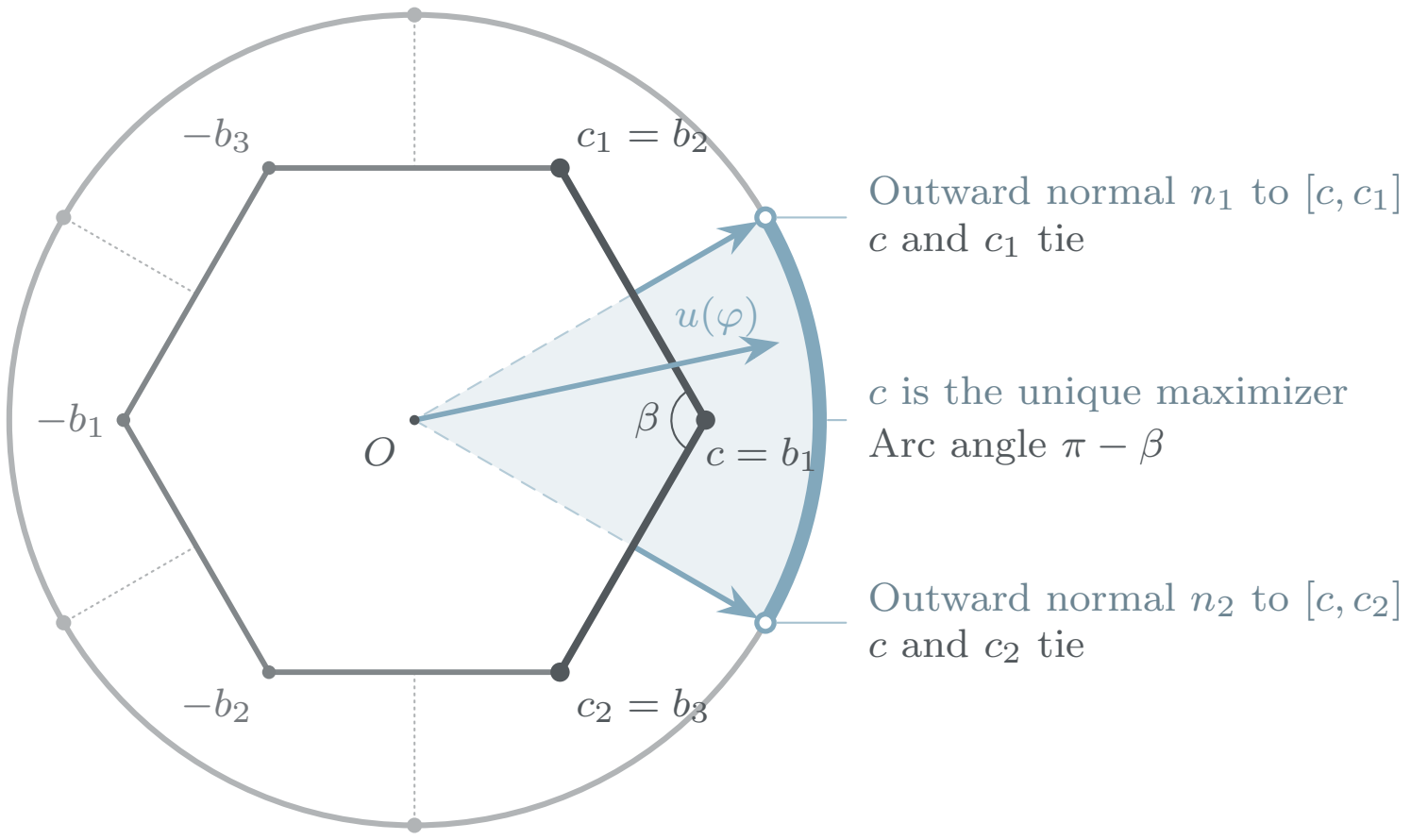
\begin{figure}[ht!]
	\centering
	\definecolor{ink}{HTML}{52585C}
	\definecolor{accent}{HTML}{82A8BC}
	\begin{tikzpicture}[scale=.8,font=\footnotesize,text=ink,line cap=round,line join=round,>=Stealth]
		\coordinate (O) at (0,0);
		\coordinate (C) at (2.55,0);
		\fill[white] (0:2.55) \foreach \a in {60,120,180,240,300}{--(\a:2.55)} --cycle;
		\fill[accent!16] (O)--(-30:3.55) arc(-30:30:3.55)--cycle;
		\draw[ink!45,line width=1.15pt] (O) circle[radius=3.55];
		\foreach \a in {90,150,210,270}{
			\draw[ink!45,densely dotted] (\a:2.21)--(\a:3.55);
			\fill[ink!45] (\a:3.55) circle(1.9pt);}
		\draw[accent!60,densely dashed] (30:2.21)--(O)--(-30:2.21);
		\foreach \a in {30,-30}{
			\draw[accent,line width=1.1pt,-{Stealth[length=2.8mm]}] (\a:2.2084)--(\a:3.48);}
		\draw[accent,line width=2.8pt] (-30:3.55) arc(-30:30:3.55);
		\draw[ink!72,line width=1.1pt] (0:2.55) \foreach \a in {60,120,180,240,300}{--(\a:2.55)} --cycle;
		\draw[ink,line width=1.5pt] (60:2.55)--(C)--(-60:2.55);
		\draw[ink] (C) ++(120:.30) arc(120:240:.30);
		\path (C) ++(180:.30) node[text=ink,anchor=east,inner sep=2pt,font=\footnotesize] {$\beta$};
		\fill[ink] (C) circle(2.4pt);
		\node[text=ink,anchor=west,inner sep=0pt] at (2.54,-.3) {$c=b_1$};
		\foreach \a/\b/\lab in {60/above right/c_1=b_2,-60/below right/c_2=b_3}{
			\fill[ink] (\a:2.55) circle(2.4pt) node[\b,inner sep=3pt,text=ink] {$\lab$};}
		\foreach \a/\b/\lab in {120/above left/-b_3,180/left/-b_1,240/below left/-b_2}{
			\fill[ink!75] (\a:2.55) circle(1.7pt) node[\b,inner sep=3pt,text=ink!80] {$\lab$};}
		\draw[accent,line width=1.05pt,->] (O)--(12:3.27) node[pos=.83,above] {$u(\varphi)$};
		\fill[ink] (O) circle(1.25pt) node[below left] {$O$};
		\foreach \a in {30,-30}{
			\draw[accent,fill=white,line width=1pt] (\a:3.55) circle(2.15pt);}
		\draw[accent!70] (30:3.55)++(.10,0)--(3.78,1.775);
		\draw[accent!70] (-30:3.55)++(.10,0)--(3.78,-1.775);
		\draw[accent!70] (3.62,0)--(3.78,0);
		\node[anchor=west,text=accent!55!ink] at (3.82,1.98) {Outward normal $n_1$ to $[c,c_1]$};
		\node[anchor=west] at (3.82,1.58) {$c$ and $c_1$ tie};
		\node[anchor=west,text=accent!55!ink] at (3.82,.23) {$c$ is the unique maximizer};
		\node[anchor=west] at (3.82,-.23) {Arc angle $\pi-\beta$};
		\node[anchor=west,text=accent!55!ink] at (3.82,-1.58) {Outward normal $n_2$ to $[c,c_2]$};
		\node[anchor=west] at (3.82,-1.98) {$c$ and $c_2$ tie};
	\end{tikzpicture}
	\caption{An illustrative example. The outer circle represents directions $u(\varphi)$. The highlighted arc consists of the directions for which $c=b_1$ maximizes $z^\mathsf{T} u(\varphi)$ over $P$. Its endpoints are the outward normals to the two edges incident to $c$.}
	\label{fig:hexagon-vertex-arc}
\end{figure}

\begin{proof}
We first identify the intervals of constant label, then use their lengths to compute \(q(\theta)\) and deduce its properties.
\begin{itemize}
	\item[(i)]
Since the $b_i$ span $\mathbb R^2$, the centrally symmetric polygon $P$ has the origin in its interior. For $u(\varphi)=(\cos\varphi,\sin\varphi)^\mathsf{T}$, linearity and the definition of $P$ give
\begin{align*}
  \max_{1\le i\le n}|b_i^\mathsf{T} u(\varphi)|
  =\max_{z\in\{\pm b_1,\ldots,\pm b_n\}}z^\mathsf{T} u(\varphi)
  =\max_{z\in P}z^\mathsf{T} u(\varphi).
\end{align*}

Thus $i$ attains the maximum absolute score exactly when one of $\pm b_i$ maximizes $z^\mathsf{T} u(\varphi)$ over $P$. Fix a vertex $c$ of $P$. We seek the angles $\varphi$ for which $c^\mathsf{T} u(\varphi)=\max_{z\in P}z^\mathsf{T} u(\varphi)$. Let $c_1$ and $c_2$ be the other endpoints of the two edges incident to $c$. By convexity, $P$ lies in the closed half-plane bounded by the line through $c$ and $c_1$ that contains $c_2$, and likewise with $c_1$ and $c_2$ interchanged. These half-planes intersect in the wedge bounded by the rays from $c$ through $c_1$ and $c_2$, so for every $z\in P$ the vector $z-c$ is a nonnegative linear combination of $c_1-c$ and $c_2-c$.

If $c$ maximizes $z^\mathsf{T} u(\varphi)$ over $P$, then 
\begin{align*}
(c_1-c)^\mathsf{T} u(\varphi)\le0 \quad\text{and}\quad (c_2-c)^\mathsf{T} u(\varphi)\le0.
\end{align*}
Conversely, suppose that these two inequalities hold. For any \(z\in P\), the preceding geometric argument gives \(z-c=\alpha(c_1-c)+\beta(c_2-c)\) with \(\alpha,\beta\ge 0\). Hence
\[
(z-c)^\mathsf{T} u(\varphi)
=\alpha(c_1-c)^\mathsf{T} u(\varphi)+\beta(c_2-c)^\mathsf{T} u(\varphi)\le 0,
\]
which implies that \(c\) attains the maximum over \(P\).  We have therefore shown that
\begin{align*}
  c^\mathsf{T} u(\varphi)=\max_{z\in P}z^\mathsf{T} u(\varphi)
  \quad\Longleftrightarrow\quad
  (c_1-c)^\mathsf{T} u(\varphi)\le0 \quad\text{and}\quad (c_2-c)^\mathsf{T} u(\varphi)\le0.
\end{align*}
Each inequality defines a closed semicircle of directions. Their intersection is the arc between the outward normals to the two incident edges and has length $\pi-\beta\in(0,\pi)$, where $\beta$ is the interior angle at $c$. In the interior of the arc both inequalities are strict, so $(z-c)^\mathsf{T} u(\varphi)<0$ for every $z\in P$ other than $c$. At either endpoint one inequality becomes an equality, so the corresponding neighbor also attains the maximum. Since a linear functional on $P$ attains its maximum at a vertex, these arcs cover all directions, and their interiors partition the circle up to the finitely many endpoints. Figure~\ref{fig:hexagon-vertex-arc} illustrates the arc for one vertex of a regular hexagon.

Since $u(\varphi+\pi)=-u(\varphi)$, the arcs for $c$ and $-c$ coincide modulo $\pi$. In the interior of this common arc, the label is the smallest index $i$ such that $b_i=\pm c$. Distinct opposite vertex pairs carry distinct labels because each index $i$ corresponds to only one pair $\{\pm b_i\}$. Thus the $K$ vertex pairs give $K$ intervals $I_k$ on $\mathbb R/\pi\mathbb Z$, each of length $\ell_k\in(0,\pi)$. Their lengths sum to $\pi$ because they partition the circle up to finitely many endpoints. Finally, $P$ has at least four vertices by central symmetry and nonempty interior, and all its vertices belong to $\{\pm b_1,\ldots,\pm b_n\}$. Hence $2\le K\le n$.

\item[(ii)] Fix $0\le\theta\le\pi/2$. By \textup{(i)}, a starting direction in $I_k$ changes label exactly when its translate by $\theta$ leaves $I_k$, apart from the endpoints and their translates, which have zero length. With $I_k-\theta$ denoting translation on the circle, we have
\begin{align*}
  \pi q(\theta)=\sum_{k=1}^K\bigl(\ell_k-|I_k\cap(I_k-\theta)|\bigr).
\end{align*}
Rotate the origin so that an interval of length $\ell$ is $I=[0,\ell)$. A point $\varphi\in I$ stays in $I$ after a shift if $\varphi+\theta<\ell$ or if $\varphi+\theta\ge\pi$ and $\varphi+\theta-\pi<\ell$. The two portions have lengths $(\ell-\theta)_+$ and $(\ell+\theta-\pi)_+$, respectively, where $a_+=\max\{a,0\}$. Since $0\le\theta\le\pi/2$, this gives
\begin{align*}
  \ell-|I\cap(I-\theta)|
  &=\ell-(\ell-\theta)_+-(\ell+\theta-\pi)_+\\
  &=\begin{cases}
    \ell,&0<\ell\le\theta,\\
    \theta,&\theta<\ell\le\pi-\theta,\\
    \pi-\ell,&\pi-\theta<\ell<\pi
  \end{cases}\\
  &=\min\{\theta,\ell,\pi-\ell\}.
\end{align*}
Substituting $\ell=\ell_k$ and summing over $k$ gives \textup{(ii)}.

\item[(iii)] For each $k$, the function $\theta\mapsto\min\{\theta,\ell_k,\pi-\ell_k\}$ is the minimum of $\theta$ and the constant $\min\{\ell_k,\pi-\ell_k\}$. It is therefore continuous, nondecreasing, and concave. By \textup{(ii)}, $q$ has the same properties and satisfies $q(0)=0$. Since $\theta=(1-2\theta/\pi)\cdot 0+(2\theta/\pi)\cdot(\pi/2)$, concavity gives the lower bound 
\[ q(\theta)\ge\left(1-\frac{2\theta}{\pi}\right)q(0)+\frac{2\theta}{\pi}q(\pi/2)
            =\frac{2\theta}{\pi}q(\pi/2).
\]
The upper bound follows because each of the $K$ summands in \textup{(ii)} is at most $\theta$,
\begin{align*}
  q(\theta)&\le\frac1\pi\sum_{k=1}^K\theta=\frac{K\theta}{\pi}.
\end{align*}
\end{itemize}
\end{proof}

\subsection{Proof of Theorem~\ref{thm:label-disagreement}}\label{sec:proof:thm:label-disagreement}
Recall that $\bar v_i=(v_i^\mathsf{T},0,\ldots,0)^\mathsf{T}\in\mathbb R^d$, and $(Z,W)$ have the Haar distribution on $\St(d,2)$. To apply Lemma~\ref{lem:projected-label-intervals}, define
\begin{align*}
  b_i=\begin{bmatrix}
  	\bar{v}_i^\mathsf{T} Z\\
  	\bar{v}_i^\mathsf{T} W\\
  \end{bmatrix},\quad P_{Z,W}=\operatorname{conv}\{\pm b_1,\ldots,\pm b_n\}.
\end{align*}
Let $K$ be the number of opposite vertex pairs of $P_{Z,W}$ and set $\kappa=\E[Z,W]{K}$.  Let $j$ be the label function of $b_1,\ldots,b_n$ as in Lemma~\ref{lem:projected-label-intervals}. For $\theta\in[0,\pi/2]$, define
\begin{align*}
	q_{Z,W}(\theta)
	&=\frac{1}{\pi}\bigl|\{\varphi\in[0,\pi):j(\varphi)\ne j(\varphi+\theta)\}\bigr|,
	\quad
	f(\theta)=\E[Z,W]{q_{Z,W}(\theta)}.
\end{align*}
We first express $q(x,h)$ as the mean angular disagreement in a random plane (i.e., show that $q(x,h)=f(\theta(x,h))$), then use this representation to derive the upper and lower bounds.
\begin{itemize}
\item[\textup{(i)}] Fix $x,h\in\mathbb S^{d-1}$ and set $\theta=\theta(x,h)$. After changing the sign of $x$ if necessary, write $x=h\cos\theta+w\sin\theta$, where $w$ is a unit vector orthogonal to $h$. When $\theta=0$, any such $w$ suffices. Take $Q\in\R^{d\times p}$ to be the first $p$ columns of a Haar orthogonal matrix $O\in\R^{d\times d}$. For $u\in\mathbb R^d$, let $L(u)$ be the smallest index maximizing $|\bar v_i^\mathsf{T} u|$. Since $v_i^\mathsf{T} Q^\mathsf{T} y=\bar v_i^\mathsf{T} O^\mathsf{T} y$, we have $i_Q(y)=L(O^\mathsf{T} y)$. Set $Z=O^\mathsf{T} h$ and $W=O^\mathsf{T} w$. Since $O$ is Haar distributed, $Z$ is uniformly distributed on $\mathbb S^{d-1}$ and, conditional on $Z$, $W$ is uniformly distributed on the unit sphere of $Z^\perp$. For the label $j$ of the projected codewords and every $s\in\mathbb R$,
\begin{align*}
  \bar v_i^\mathsf{T}(Z\cos s+W\sin s)
  &=b_i^\mathsf{T}(\cos s,\sin s)^\mathsf{T},\\
  L(Z\cos s+W\sin s)&=j(s).
\end{align*}
Since $O^\mathsf{T} h=Z$ and $O^\mathsf{T} x=Z\cos\theta+W\sin\theta$, taking $s=0$ and $s=\theta$ gives $i_Q(h)=j(0)$ and $i_Q(x)=j(\theta)$, respectively. Hence
\begin{align*}
	q(x,h)=\Pr[Q]{i_Q(x)\ne i_Q(h)}=\Pr[Z,W]{j(0)\ne j(\theta)}.
\end{align*}

To recover the angular length in Lemma~\ref{lem:projected-label-intervals}, take $\varphi$ uniform on $[0,\pi)$ independently of $(Z,W)$. For every fixed $\varphi$, Haar invariance and the angle addition formulas give
\begin{align*}
  (Z_\varphi,W_\varphi)&=(Z\cos\varphi+W\sin\varphi,-Z\sin\varphi+W\cos\varphi)
      \ \overset{\mathrm d}{=}\ (Z,W),\\
  Z_\varphi\cos\theta+W_\varphi\sin\theta
      &=Z\cos(\varphi+\theta)+W\sin(\varphi+\theta).
\end{align*}
Thus both labels shift by the same angle. Conditioning on $(Z,W)$ identifies the inner probability with its normalized angular length and yields
\begin{align*}
  q(x,h)&=\Pr[Z,W,\varphi]{j(\varphi)\ne j(\varphi+\theta)}=\E[Z,W]{\frac{1}{\pi}\int_0^\pi
          \mathbf 1_{\{j(s)\ne j(s+\theta)\}}\,ds}  =\E[Z,W]{q_{Z,W}(\theta)}=f(\theta).
\end{align*}
The smallest-index rule for finitely many continuous scores makes the indicator measurable.

To use the interval formula under this expectation, we verify that the projected points span the plane almost surely. Generate $(Z,W)$ by orthonormalizing the columns of a $d\times2$ standard Gaussian matrix $G$. Writing $G=[Z,W]R$, the triangular matrix $R$ is almost surely invertible, and
\begin{align*}
  [b_1,b_2]=R^{-\mathsf{T}}G^\mathsf{T}[\bar v_1,\bar v_2].
\end{align*}
The two rows of $G^\mathsf{T}[\bar v_1,\bar v_2]$ are independent Gaussian vectors, each with covariance
\begin{align*}
  [\bar v_1,\bar v_2]^\mathsf{T}[\bar v_1,\bar v_2]
  =\begin{pmatrix}1&v_1^\mathsf{T} v_2\\v_1^\mathsf{T} v_2&1\end{pmatrix},
  \quad 1-(v_1^\mathsf{T} v_2)^2>0.
\end{align*}
The positive determinant gives each row a density on $\mathbb R^2$. The first row is almost surely nonzero and, conditional on it, the second almost surely misses its span. Thus $b_1,b_2$ are linearly independent. For any distinct signed codewords $u,v$, $G^\mathsf{T}(u-v)$ has distribution $N(0,\|u-v\|_2^2 I_2)$, so their projections coincide with probability zero. Taking a finite union over pairs shows that all $2n$ signed projected points are distinct almost surely.

On this probability-one event, Lemma~\ref{lem:projected-label-intervals} gives the interval formula for $q_{Z,W}(\theta)$ for every $\theta\in[0,\pi/2]$. Taking expectations gives
\begin{align*}
  f(\theta)=\frac{1}{\pi}\E[Z,W]{\sum_{k=1}^K\min\{\theta,\ell_k,\pi-\ell_k\}}.\numberthis\label{eq:explicit-formula}
\end{align*}
Here $K$ and the lengths $\ell_k$ depend on $(Z,W)$. Averaging preserves monotonicity, concavity, and the value zero at the origin. Since $q_{Z,W}$ is almost surely continuous and $0\le q_{Z,W}\le1$, dominated convergence gives continuity of $f$. For fixed $h$, continuity of $x\mapsto\theta(x,h)$ now gives continuity of $x\mapsto q(x,h)$.

\item[\textup{(ii)}] Since the projected codewords span $\mathbb R^2$ almost surely by
part~(i), Lemma~\ref{lem:projected-label-intervals}(i) gives
$2\le K\le n$ almost surely. Taking expectations yields
$2\le\kappa\le n$. Each summand in the formula for $f(\theta)$ is at most $\theta$, so $f(\theta)\le\theta\,\E[Z,W]{K}/\pi=\kappa\theta/\pi$. For the lower bound, concavity and $f(0)=0$ give $f(\theta)\ge(2\theta/\pi)f(\pi/2)$.

For the lower bound it remains to show that $f(\pi/2)\ge1/2$. Take independent standard Gaussian vectors $g,y\in\mathbb R^d$. We first bound their label disagreement from below and then identify it with the mean of $f$ at their projective angle. Set $\omega_i=\Pr[g]{L(g)=i}$ and fix $j\ne i$. Reflection in the hyperplane perpendicular to $\bar v_i-\bar v_j$ exchanges these two unit vectors and preserves the law of $g$. Their absolute scores tie only when $g$ is orthogonal to $\bar v_i-\bar v_j$ or $\bar v_i+\bar v_j$, each an event of probability zero. Thus $\omega_i\le\Pr[g]{|\bar v_i^\mathsf{T} g|>|\bar v_j^\mathsf{T} g|}=1/2$. By independence of $g$ and $y$,
\begin{align*}
  \Pr[g,y]{L(g)\ne L(y)}
  &=1-\sum_{i=1}^n\Pr[g]{L(g)=i}\Pr[y]{L(y)=i}
    =1-\sum_{i=1}^n\omega_i^2\\
  &\ge 1-\bigl(\max_i\omega_i\bigr)\sum_{i=1}^n\omega_i\ge\tfrac12.
\end{align*}

Let $O$ be a Haar orthogonal matrix independent of $(g,y)$. Conditional on $O$, the vectors $O^\mathsf{T} g$ and $O^\mathsf{T} y$ are again independent standard Gaussians. Thus $(O^\mathsf{T} g,O^\mathsf{T} y)$ has the same joint law as $(g,y)$. Applying this identity and then conditioning on $(g,y)$ gives
\begin{align*}
  \Pr[g,y]{L(g)\ne L(y)}
  &=\Pr[g,y,O]{L(O^\mathsf{T} g)\ne L(O^\mathsf{T} y)}=\E[g,y]{\Pr[O]{L(O^\mathsf{T} g)\ne L(O^\mathsf{T} y)\mid g,y}}.
\end{align*}
Given $(g,y)$, their unit directions $u=g/\|g\|_2$ and $v=y/\|y\|_2$ are fixed almost surely, as is their projective angle $\alpha=\theta(u,v)$. The conditional law of $O$ is still Haar by independence. Since positive rescaling preserves $L$, and the first $p$ columns $Q$ of $O$ satisfy $L(O^\mathsf{T} u)=i_Q(u)$ and $L(O^\mathsf{T} v)=i_Q(v)$, the inner probability is
\begin{align*}
  \Pr[O]{L(O^\mathsf{T} g)\ne L(O^\mathsf{T} y)\mid g,y}
    &=\Pr[Q]{i_Q(u)\ne i_Q(v)\mid g,y}=q(u,v)=f(\alpha).
\end{align*}
Taking the expectation over $(g,y)$ and using monotonicity on $[0,\pi/2]$ yields
\begin{align*}
  \tfrac12\le\Pr[g,y]{L(g)\ne L(y)}
  =\E[g,y]{f(\alpha)}\le f(\pi/2).
\end{align*}
Since $d_\pm(x,h)=2\sin(\theta/2)\le\theta$ and $f(\theta)$ is a probability, the averaged bounds now give
\begin{align*}
  \frac{d_\pm(x,h)}{\pi}\le\frac{\theta}{\pi}
  \le\frac{2\theta}{\pi}f(\pi/2)\le q(x,h)
  \le\min\Big\{1,\frac{\kappa\theta}{\pi}\Big\}.\qedhere
\end{align*}
\end{itemize}

\subsection{Proof of Lemma~\ref{lem:kappa-bounds}}\label{sec:proof:lem:kappa-bounds}

We first express $\kappa$ as a sum of external angles of the edges of $P:=\operatorname{conv}\{\pm\bar v_i:1\le i\le n\}$. The polytope $P$ is full-dimensional in $E:=\operatorname{span}\{\bar v_1,\ldots,\bar v_n\}$, and Assumption~\ref{ass:codebook} gives $\dim E\ge2$. Let $L$ be a uniformly random two-dimensional subspace of $E$, and let $\pi_L:E\to L$ denote the orthogonal projection. Writing $f_1$ for the number of edges of a polygon, we have
\begin{align*}
  2\kappa=\E[L]{f_1(\pi_L(P))}.
\end{align*}
Indeed, a standard Gaussian map $A:\mathbb R^d\to\mathbb R^2$ restricts to a standard Gaussian map on $E$ in any orthonormal basis. Orthonormalizing the rows of $A$ or of its restriction to $E$ changes the same image $AP$ by an invertible planar linear map almost surely. The resulting row spaces are uniform random planes in $\mathbb R^d$ and $E$, respectively. Thus the two projected polygons have the same distribution of edge counts, and each polygon has as many edges as vertices.

For each edge $e\in\mathcal F_1(P)$, let $\gamma(e,P)$ be its normalized external angle, the solid angle of its normal cone measured in the orthogonal complement of the edge direction within $E$. For $\dim E>2$, the random-projection formula \cite[Theorem~8.3.1]{SchneiderWeil2008} with projection dimension two and face dimension one gives
\begin{align*}
  \E[L]{f_1(\pi_L(P))}=2\sum_{e\in\mathcal F_1(P)}\gamma(e,P).
\end{align*}
When $\dim E=2$, we have $L=E$ and $\gamma(e,P)=1/2$ for every edge, so the identity also holds. Consequently,
\begin{align*}
	\kappa=\sum_{e\in\mathcal F_1(P)}\gamma(e,P).
\end{align*}

To bound this sum, weight each external angle by the length of its edge. If $z,z'$ are the endpoints of an edge $e$, they are distinct signed codewords. Assumption~\ref{ass:codebook} gives $\langle z,z'\rangle\le\mu_0$ for different codeword indices, and antipodal endpoints have inner product $-1$. Hence $|e|^2=2-2\langle z,z'\rangle\ge2(1-\mu_0)$. By the external-angle formula for the first intrinsic volume $V_1(P)$ in the Steiner normalization \cite[Sec.~2.1]{KabluchkoZaporozhets2019},
\begin{align*}
  \kappa
  &\le \frac{1}{\sqrt{2(1-\mu_0)}}\sum_{e\in\mathcal F_1(P)}|e|\,\gamma(e,P)
   =\frac{V_1(P)}{\sqrt{2(1-\mu_0)}}=\sqrt{\frac{\pi}{1-\mu_0}}\,w,
\end{align*}
where the last equality follows from Sudakov's formula \cite[Theorem~2.1]{KabluchkoZaporozhets2019} applied to $P$, whose Gaussian width is $w$. For the symmetrized codebook $\{\pm v_j:1\le j\le n\}\subset\mathbb S^{p-1}$, Vershynin's bounds~\cite[Lemma~7.5.5 and Exercise~2.38(a)]{vershynin2026high} give $w\le\min\{\sqrt p,\sqrt{2\log(2n)}\}$. Combining the preceding estimates with $2\le\kappa\le n$ from Theorem~\ref{thm:label-disagreement} yields the claimed inequalities.


\section{Proofs for Section~\ref{sec:main02}}
\label{sec:proof:main02}

\subsection{A uniform bound for label disagreement}\label{sec:symmetrization}

For a fixed true direction $h$, we bound $q(x,h)$ simultaneously over $x\in\mathbb S^{d-1}$ in terms of the empirical label disagreement
\begin{align*}
  \widehat q_T(x,h):=\frac1T\sum_{t=1}^T\mathbf1_{\{i_{Q_t}(x)\ne I_t\}}
\end{align*}
using the symmetrization argument. To this end, we first count the distinct disagreement patterns that arise as \(x\) varies over the sphere.

\begin{lemma}
\label{lem:sign-pattern-count}
Let $M\ge0$ and $d\ge1$ be integers, and let $\ell_1,\ldots,\ell_M$
be affine functions on $\mathbb{R}^d$. Define
\begin{align*}
  \Sigma:=\left\{\bigl(\operatorname{sgn}\ell_1(x),\ldots,
    \operatorname{sgn}\ell_M(x)\bigr):x\in\mathbb{R}^d\right\},
\end{align*}
where $\operatorname{sgn}$ takes values in $\{-1,0,1\}$. Then
\begin{align*}
  |\Sigma|   \le\left[e\left(1+\frac{2M}{d}\right)\right]^d.
\end{align*}
\end{lemma}

\begin{proof}
We count the patterns in $\Sigma$ by first fixing the affine subspace determined by their zero coordinates. Write $\ell_i(x)=a_i^\mathsf{T} x+b_i$. For a pattern $\sigma\in\Sigma$, choose a point $x_0$ realizing it and let $Z=\{i:\sigma_i=0\}$. Choose $I\subseteq Z$ such that the vectors $a_i$, $i\in I$, form a basis of $\operatorname{span}\{a_i:i\in Z\}$, and write $k=|I|$. Since $\ell_i(x)=a_i^\mathsf{T}(x-x_0)$ for every $i\in Z$, the common zero set satisfies
\begin{align*}
  L:=\{x:\ell_i(x)=0\text{ for all }i\in Z\}
  =\{x:\ell_i(x)=0\text{ for all }i\in I\},\quad \dim L=d-k.
\end{align*}
Thus $I$ determines $L$, which in turn determines $Z$, since the functions indexed by $Z$ vanish identically on $L$, and every other function is nonzero at $x_0\in L$.

For fixed $I$, it remains to count the strict sign patterns of the functions $\ell_i|_L$ with $i\notin Z$. Nonzero constants have fixed signs, and the zero sets of the nonconstant restrictions form at most $M-|Z|\le M-k$ hyperplanes in $L$. Each region of their complement has constant signs. Conversely, the points realizing any given strict sign pattern form an intersection of open half-spaces in $L$, which is convex and hence connected whenever nonempty. The number of such patterns therefore equals the number of regions.

An arrangement of at most $N$ hyperplanes in an $r$-dimensional affine space has at most $\sum_{j=0}^r\binom Nj$ regions \cite[Section~6.1]{matousek2002lectures}. Indeed, adding a distinct hyperplane splits each region it meets in two, and the sections of these regions are precisely the regions cut out on the new hyperplane by the preceding ones. The maximum region count therefore satisfies $R(N,r)\le R(N-1,r)+R(N-1,r-1)$ for $N,r\ge1$. The bound follows from $R(0,r)=R(N,0)=1$ and Pascal's identity.

Applying this bound in $L$ gives at most $\sum_{j=0}^{d-k}\binom{M-k}{j}$ patterns for each $I$. Every realizable pattern admits at least one such $I$, and there are at most $\binom Mk$ choices of size $k$. Summing and grouping terms by $m=k+j$ gives
\begin{align*}
  |\Sigma|
  &\le \sum_{k=0}^{\min(d,M)}\binom Mk\sum_{j=0}^{d-k}\binom{M-k}{j}
   = \sum_{m=0}^{\min(d,M)}\binom Mm\sum_{k=0}^m\binom mk
   = \sum_{m=0}^{\min(d,M)}2^m\binom Mm ,
\end{align*}
where we used $\binom Mk\binom{M-k}{m-k}=\binom Mm\binom mk$ and take $\binom Nj=0$ for $j>N$. To bound the last sum, choose $u=d/(d+2M)\in(0,1]$. Since $u^m\ge u^d$ for $m\le d$ and $2Mu\le d$, the binomial theorem gives
\begin{align*}
  |\Sigma|\le u^{-d}\sum_{m=0}^M\binom Mm(2u)^m
  =u^{-d}(1+2u)^M\le u^{-d}e^{2Mu}
  \le \left[e\left(1+\frac{2M}{d}\right)\right]^d .
\end{align*}
\end{proof}

\begin{lemma}
\label{lem:disagreement-pattern-count}
Let $h\in\mathbb{S}^{d-1}$, let $T\ge1$ be an integer, and fix
$R=(R_1,\ldots,R_{2T})$ with $R_i\in\St(d,p)$. For
$x\in\mathbb{S}^{d-1}$, define
\begin{align*}
  \zeta_i(x)&:=\mathbf{1}_{\{i_{R_i}(x)\ne i_{R_i}(h)\}},
    \quad i=1,\ldots,2T,\\
  z(x)&:=(\zeta_1(x),\ldots,\zeta_{2T}(x)),\\
  \mathcal Z_R&:=\left\{z(x):x\in\mathbb{S}^{d-1}\right\}.
\end{align*}
Then
\begin{align*}
  |\mathcal Z_R|
  \le\left[e\left(1+\frac{8T(n-1)}d\right)\right]^d.
\end{align*}
\end{lemma}

\begin{proof}
Fix $h$ and $R_1,\ldots,R_{2T}$. To bound the number of vectors $z(x)$, we first determine which score comparisons specify each coordinate $\zeta_i(x)$ and then count the joint sign patterns that determine all these comparisons.

\begin{itemize}
	\item[(i)]\textbf{Characterize agreement for one design.}
Fix $i\in\{1,\ldots,2T\}$ and write $J_i=i_{R_i}(h)$ for its reference label. For each competing label $j\ne J_i$, let $\Delta_{i,j}(x)$ be the score of $J_i$ minus the score of $j$,
\begin{align*}
  \Delta_{i,j}(x)=(v_{J_i}^\mathsf{T} R_i^\mathsf{T} x)^2-(v_j^\mathsf{T} R_i^\mathsf{T} x)^2.
\end{align*}
If $i_{R_i}(x)=J_i$, then $J_i$ attains the maximum score. Its score must strictly exceed that of every $j<J_i$, since a tie with a smaller index would exclude $J_i$ under the smallest-index rule. A tie with $j>J_i$ is allowed. Conversely, if all these comparisons hold, then $J_i$ attains the maximum and every other maximizing index exceeds $J_i$. Hence
\begin{align*}
  \zeta_i(x)=0
  \quad\Longleftrightarrow\quad i_{R_i}(x)=J_i
  \quad\Longleftrightarrow\quad
  \begin{cases}
    \Delta_{i,j}(x)>0  & \text{for every } j<J_i,\\
    \Delta_{i,j}(x)\ge 0 & \text{for every } j>J_i.
  \end{cases}
\end{align*}
If any required comparison fails, then $\zeta_i(x)=1$.

\item[(ii)]\textbf{Express each comparison in terms of linear signs.}
Factoring the difference of squares and collecting the terms linear in $x$ gives
\begin{align*}
  \Delta_{i,j}(x)
  &=\bigl(v_{J_i}^\mathsf{T} R_i^\mathsf{T} x-v_j^\mathsf{T} R_i^\mathsf{T} x\bigr)
    \bigl(v_{J_i}^\mathsf{T} R_i^\mathsf{T} x+v_j^\mathsf{T} R_i^\mathsf{T} x\bigr)\\
  &=\bigl\langle R_i(v_{J_i}-v_j),x\bigr\rangle
    \bigl\langle R_i(v_{J_i}+v_j),x\bigr\rangle .
\end{align*}
The sign of $\Delta_{i,j}(x)$ is the product of the signs of the two factors. Equal nonzero signs give a positive difference, opposite nonzero signs give a negative difference, and a zero in either factor gives a tie. In the tie case the comparison in Step~(i) fails for $j<J_i$ and holds for $j>J_i$. Thus the two signs, each taking values in $\{-1,0,1\}$, determine whether the required comparison holds, including on its boundary.

\item[(iii)]\textbf{Bound the number of disagreement vectors by the number of joint sign patterns.}
For $x\in\mathbb R^d$, collect the two signs from each comparison in the vector
\begin{align*}
  \sigma(x)=\Bigl(
  \operatorname{sgn}\langle R_i(v_{J_i}-v_j),x\rangle,\,
  \operatorname{sgn}\langle R_i(v_{J_i}+v_j),x\rangle
  \Bigr)_{1\le i\le 2T,\;1\le j\le n,\;j\ne J_i}.
\end{align*}
If two candidates $x,y\in\mathbb S^{d-1}$ satisfy $\sigma(x)=\sigma(y)$, then Step~(ii) gives the same sign for every corresponding score difference. Step~(i) therefore gives $\zeta_i(x)=\zeta_i(y)$ for every $i$, so $z(x)=z(y)$. Hence each realized sign pattern on the sphere determines one disagreement vector, and every vector in $\mathcal Z_R$ arises in this way. It follows that
\begin{align*}
  |\mathcal Z_R|
  &\le \bigl|\{\sigma(x):x\in\mathbb S^{d-1}\}\bigr|
   \le \bigl|\{\sigma(x):x\in\mathbb R^d\}\bigr|,
\end{align*}
where the second inequality follows from $\mathbb S^{d-1}\subset\mathbb R^d$.

\item[(iv)]\textbf{Apply Lemma~\ref{lem:sign-pattern-count}.}
Each of the $2T$ designs contributes $n-1$ comparisons, with two linear forms per comparison. Thus $\sigma(x)$ records the signs of $M=(2T)(n-1)\cdot 2=4T(n-1)$ linear forms, counted with multiplicity. These forms are fixed as $x$ varies, so Lemma~\ref{lem:sign-pattern-count} applies on $\mathbb R^d$. Substituting this value of $M$ into its bound yields
\begin{align*}
  |\mathcal Z_R|
  \le \bigl|\{\sigma(x):x\in\mathbb R^d\}\bigr|
  \le \left[e\left(1+\frac{2M}{d}\right)\right]^d
  = \left[e\left(1+\frac{8T(n-1)}{d}\right)\right]^d .
\end{align*}
\end{itemize}
\end{proof}

The pattern count in Lemma~\ref{lem:disagreement-pattern-count} yields the following bound on the population disagreement, uniformly over all candidates.

\begin{lemma}
\label{lem:uniform-disagreement-bound}
Suppose that Assumptions~\ref{ass:random-design} and~\ref{ass:codebook}
hold. There exists an absolute constant $C>0$ such that, for every fixed
$h\in\mathbb{S}^{d-1}$ and every $\delta\in(0,1)$,
\begin{align*}
  \sup_{x\in\mathbb{S}^{d-1}}
    \left\{q(x,h)-4\widehat q_T(x,h)\right\}
  \le\frac CT\left[
    d\log\left(e\left(1+\frac{Tn}{d}\right)\right)
    +\log\frac2\delta
  \right]
\end{align*}
with probability at least $1-\delta$ over $Q_1,\ldots,Q_T$.
\end{lemma}

\begin{proof}
The proof follows a standard symmetrization argument in statistical learning theory \cite{anthony1999neural,vanderVaartWellner1996}, together with the pattern count in Lemma~\ref{lem:disagreement-pattern-count}.
Fix $h\in\mathbb S^{d-1}$ and $\delta\in(0,1)$. For $\epsilon>0$, the event that the desired bound fails at threshold $\epsilon$ is
\begin{align*}
  E_\epsilon:=\left\{\exists x\in\mathbb S^{d-1}:\ q(x,h)>4\widehat q_T(x,h)+\epsilon\right\}.
\end{align*}
We first bound $\Pr{E_\epsilon}$ by comparing the observed disagreements with those on an independent sample. We then choose $\epsilon$ so that this probability is at most $\delta$.

\begin{itemize}
\item[(i)]\textbf{Reduction to a two-sample event.}
Let $\mathcal Q=(Q_1,\ldots,Q_T)$ and let $\mathcal Q'=(Q'_1,\ldots,Q'_T)$ be an independent copy. Write $\widehat q'_T(x,h)$ for the empirical disagreement on $\mathcal Q'$. We claim that $\Pr{E_\epsilon}\le 2\Pr{F_\epsilon}$ whenever $T\epsilon\ge 8$, where
\begin{align*}
  F_\epsilon:=\left\{\exists x\in\mathbb S^{d-1}:\ \widehat q'_T(x,h)>2\widehat q_T(x,h)+\epsilon/2\right\}.
\end{align*}
Both events are measurable. Indeed, for each fixed choice of labels, the tie rule gives finitely many strict or weak inequalities between continuous scores, and $q(\cdot,h)$ is continuous by Theorem~\ref{thm:label-disagreement}. Writing each strict inequality $g>0$ as a countable union of inequalities $g\ge 1/j$ expresses each event as a countable union of projections of compact sets of designs and candidates.

Fix a realization of $\mathcal Q$ in $E_\epsilon$ and take any $x$ witnessing this event. Then $q(x,h)>\epsilon$ and $q(x,h)/2>2\widehat q_T(x,h)+\epsilon/2$. Thus the same $x$ witnesses $F_\epsilon$ whenever $\widehat q'_T(x,h)\ge q(x,h)/2$. With $\mathcal Q$ and this $x$ fixed, $T\widehat q'_T(x,h)$ is binomial with parameters $T$ and $q(x,h)$. Chebyshev's inequality gives
\begin{align*}
  \Pr[\mathcal Q']{\widehat q'_T(x,h)<q(x,h)/2}
  &\le \frac{q(x,h)(1-q(x,h))/T}{(q(x,h)/2)^2}
  \le \frac{4}{T\epsilon}.
\end{align*}
Hence $\Pr{F_\epsilon\mid\mathcal Q}\ge 1/2$ for every such realization when $T\epsilon\ge 8$. Integrating over the first sample yields the claimed reduction,
\begin{align*}
  \Pr{F_\epsilon}
  =\E[\mathcal Q]{\Pr{F_\epsilon\mid\mathcal Q}}
  \ge \E[\mathcal Q]{\mathbf 1_{E_\epsilon}\Pr{F_\epsilon\mid\mathcal Q}}
  \ge \tfrac12\Pr{E_\epsilon}.
\end{align*}

\item[(ii)]\textbf{Random exchanges within pairs.}
Pool the designs as $R=(Q_1,\ldots,Q_T,Q'_1,\ldots,Q'_T)$ and use the set $\mathcal Z_R$ of disagreement patterns from Lemma~\ref{lem:disagreement-pattern-count}. Independently of $R$, draw independent uniform signs $\sigma_1,\ldots,\sigma_T$. Exchange $Q_t$ and $Q'_t$ when $\sigma_t=-1$ and keep their order when $\sigma_t=1$. The exchanged samples have the same joint law as the original samples.

Fix $R$ and a pattern $z\in\mathcal Z_R$. Let $k$ and $l$ be its disagreement counts in the first and second samples after the exchanges. Each exchange preserves the total count and reverses the sign of the corresponding difference. Hence
\begin{align*}
  k+l=S_z:=\sum_{t=1}^T(z_t+z_{T+t}),\quad
  l-k=\sum_{t=1}^T\sigma_t(z_{T+t}-z_t).
\end{align*}
The pattern witnesses $F_\epsilon$ after the exchanges precisely when $l>2k+T\epsilon/2$. Since $2(l-2k)=3(l-k)-(k+l)$, the corresponding event in the signs is
\begin{align*}
  A_z:=\left\{\sum_{t=1}^T\sigma_t(z_{T+t}-z_t)>\frac{S_z+T\epsilon}{3}\right\}.
\end{align*}
For the fixed designs, the exchanged samples satisfy $F_\epsilon$ exactly when at least one pattern witnesses it. Averaging over $R$ and using invariance under the exchanges therefore gives
\begin{align*}
  \Pr{F_\epsilon}=\E[R]{\Pr[\sigma]{\bigcup_{z\in\mathcal Z_R}A_z\,\middle|\,R}}.
\end{align*}

\item[(iii)]\textbf{Concentration for each pattern and choice of threshold.}
To bound $\Pr[\sigma]{A_z\mid R}$, let $r_z$ be the number of pairs for which $z_t\ne z_{T+t}$. Each such pair contributes one disagreement to $S_z$, so $r_z\le S_z$. If $r_z=0$, the sum defining $A_z$ vanishes and $A_z$ is empty. Otherwise the sum has $r_z$ nonzero terms, each an independent uniform sign. Hoeffding's inequality gives
\begin{align*}
  \Pr[\sigma]{A_z\mid R}
  &\le \exp\left(-\frac{(S_z+T\epsilon)^2}{18r_z}\right)
   \le \exp\left(-\frac{(S_z+T\epsilon)^2}{18S_z}\right)
   \le \exp(-2T\epsilon/9),
\end{align*}
where the last inequality uses $(S_z+T\epsilon)^2\ge 4S_zT\epsilon$. By Lemma~\ref{lem:disagreement-pattern-count}, $\log|\mathcal Z_R|\le H_T$ for every $R$, where $H_T:=d\log[e(1+8T(n-1)/d)]$. A union bound in Step (ii) followed by the reduction in Step (i) yields, for $T\epsilon\ge 8$,
\begin{align*}
  \Pr{E_\epsilon}\le 2\Pr{F_\epsilon}\le 2\exp(H_T-2T\epsilon/9).
\end{align*}
Since $2/9\ge 1/32$, it suffices to choose $\epsilon=(32/T)(H_T+\log(2/\delta))$. Then $T\epsilon\ge 32d\ge 8$ and $\Pr{E_\epsilon}\le 2\exp(H_T-T\epsilon/32)=\delta$. On the complement of $E_\epsilon$ we obtain
\begin{align*}
  \sup_{x\in\mathbb S^{d-1}}\left\{q(x,h)-4\widehat q_T(x,h)\right\}
  \le \frac{32}{T}\left(H_T+\log\frac{2}{\delta}\right).
\end{align*}
Finally, $1+8T(n-1)/d\le 8(1+Tn/d)$ and $\log(e(1+Tn/d))\ge 1$, so $H_T\le (1+\log 8)d\log(e(1+Tn/d))$. Absorbing the numerical factors into $C$ proves the lemma.
\end{itemize}
\end{proof}

\subsection{Proof of Theorem~\ref{thm:consistency-radius}}\label{sec:proof:thm:consistency-radius}

\paragraph{High-probability bound.}

By Theorem~\ref{thm:label-disagreement}, $d_\pm(x,h)\le\pi q(x,h)$ for every $x\in\mathbb S^{d-1}$. It therefore suffices to bound the population disagreement uniformly over $C_T(h)$. For fixed $h$, the bound in Lemma~\ref{lem:uniform-disagreement-bound} holds simultaneously for all $x$ with probability at least $1-\delta$. Since $\widehat q_T(x,h)=0$ for every $x\in C_T(h)$, on this event
\begin{align*}
  \sup_{x\in C_T(h)}d_\pm(x,h)
  \le\pi\sup_{x\in C_T(h)}q(x,h)
  \le\frac CT\left[d\log \left(e\left(1+\frac{Tn}{d}\right)\right)+\log\frac2\delta\right].
\end{align*}
The deterministic bound $d_\pm(x,h)\le\sqrt2$ gives the other term in the minimum. This proves the high-probability bound.

\paragraph{Expected error.}
Fix $h$ and let $\widehat h$ be any measurable estimator. Applying Lemma~\ref{lem:uniform-disagreement-bound} with $\delta=e^{-s}$ gives, for $s>0$,
\begin{align*}
  \Pr[h]{q(\widehat h,h)-4\widehat q_T(\widehat h,h)>
  \frac CT\left[d\log \left(e\left(1+\frac{Tn}{d}\right)\right)+\log2+s\right]}\le e^{-s}.
\end{align*}
The event in the lemma is uniform over candidates, so this bound holds for the data-dependent $\widehat h$. Integrating the positive tail above the threshold at $s=0$ adds at most $(C/T)\int_0^\infty e^{-s}\,ds=C/T$. Since $d\ge2$, the constant terms can be absorbed, giving
\begin{align*}
  \E[h]{q(\widehat h,h)}\le4\E[h]{\widehat q_T(\widehat h,h)}
  +\frac{Cd}{T}\log \left(e\left(1+\frac{Tn}{d}\right)\right).
  \numberthis\label{eq:expected-disagreement}
\end{align*}
For $\widehat h=\widehat h_{\rm c}$, the empirical disagreement vanishes almost surely. Using $d_\pm\le\pi q$ and $d_\pm\le\sqrt2$ and then taking the supremum over $h$ proves the expected-error bound.

\subsection{Softmax loss bounds}
\label{sec:softmax-recovery}


\begin{lemma}
\label{lem:disagreement-loss-bound}
Fix $h\in\mathbb{S}^{d-1}$ and designs $Q_1,\ldots,Q_T\in\St(d,p)$,
and let $I_t=i_{Q_t}(h)$ under the prescribed smallest-index
tie-breaking rule. For every $x\in\mathbb{S}^{d-1}$ and every $\tau>0$,
\begin{align*}
  \widehat q_T(x,h)\le\frac{L_{\tau,T}(x)}{\log2}.
\end{align*}
\end{lemma}

\begin{proof}
Fix $x\in\mathbb{S}^{d-1}$ and $\tau>0$. For each $t$, if
$i_{Q_t}(x)\ne I_t$, then $j=i_{Q_t}(x)$ is distinct from $I_t$.
Since $j$ maximizes the score, we have
\begin{align*}
	(v_j^\mathsf{T} Q_t^\mathsf{T} x)^2
	\ge (v_{I_t}^\mathsf{T} Q_t^\mathsf{T} x)^2.
\end{align*}
Consequently, the softmax definition gives
\begin{align*}
	p_{\tau,I_t}(Q_t,x) &= \frac{\exp\bigl((v_{I_t}^\mathsf{T} Q_t^\mathsf{T} x)^2/\tau\bigr)}
	{\sum_{k=1}^n\exp\bigl((v_k^\mathsf{T} Q_t^\mathsf{T} x)^2/\tau\bigr)}\le
	\frac{\exp\bigl((v_{I_t}^\mathsf{T} Q_t^\mathsf{T} x)^2/\tau\bigr)}
	{\exp\bigl((v_{I_t}^\mathsf{T} Q_t^\mathsf{T} x)^2/\tau\bigr)
		+\exp\bigl((v_j^\mathsf{T} Q_t^\mathsf{T} x)^2/\tau\bigr)}\le\frac12.
\end{align*}
This remains valid when the two scores are equal. Since $-\log p\ge0$ for $0<p\le1$ and $-\log p\ge\log2$ for $0<p\le1/2$, we obtain
\begin{align*}
	\mathbf{1}_{\{i_{Q_t}(x)\ne I_t\}}
	\le\mathbf{1}_{\{p_{\tau,I_t}(Q_t,x)\le1/2\}}
	\le\frac{-\log p_{\tau,I_t}(Q_t,x)}{\log2}.
\end{align*}
Averaging over $t$ and using $I_t=i_{Q_t}(h)$ yields
\begin{align*}
	\widehat q_T(x,h)
	&=\frac1T\sum_{t=1}^T\mathbf{1}_{\{i_{Q_t}(x)\ne I_t\}}\le\frac1{T\log2}\sum_{t=1}^T
	\bigl(-\log p_{\tau,I_t}(Q_t,x)\bigr)=\frac{L_{\tau,T}(x)}{\log2}.
\end{align*}
\end{proof}

For a global minimizer $\widehat h_{\mathrm{soft}}$, Lemma~\ref{lem:disagreement-loss-bound} and $L_{\tau,T}(\widehat h_{\mathrm{soft}})\le L_{\tau,T}(h)$ reduce the control of empirical disagreement to a bound on the loss at the true signal.

\begin{lemma}
\label{lem:truth-loss-bound}
Suppose that Assumptions~\ref{ass:random-design} and~\ref{ass:codebook}
hold. For every
deterministic $\tau>0$, every fixed $h\in\mathbb{S}^{d-1}$ and every
$\delta\in(0,1)$,
\begin{align*}
  L_{\tau,T}(h)
  \le\frac{2e\,n^2\sqrt{d\tau}}{(1-\mu_0^2)^{1/4}}
    +\frac{\log n}{T}\log\frac1\delta
\end{align*}
with probability at least $1-\delta$ over $Q_1,\ldots,Q_T$.
\end{lemma}

\begin{proof}
For a fixed $\tau>0$ and an independent Haar design $Q$, write
\begin{align*}
  \ell_\tau(Q):=-\log p_{\tau,i_Q(h)}(Q,h).
\end{align*}
Since $L_{\tau,T}(h)=T^{-1}\sum_{t=1}^T\ell_\tau(Q_t)$, the Chernoff
argument gives, for every $r>0$ and $\lambda>0$,
\begin{align*}
  \Pr{L_{\tau,T}(h)>r}
  &=\Pr{\exp\bigl(\lambda T L_{\tau,T}(h)\bigr)
      >\exp(\lambda Tr)}\\
  &\le\exp(-\lambda Tr)
    \E{\exp\left(\lambda\sum_{t=1}^T\ell_\tau(Q_t)\right)}\\
  &=\exp(-\lambda Tr)
    \prod_{t=1}^T\E{\exp\bigl(\lambda\ell_\tau(Q_t)\bigr)},
\end{align*}
where the last equality uses independence. We therefore need to bound the exponential moment of the single-sample loss.

Let $I=i_Q(h)$. Since $I$ maximizes the score,
\begin{align*}
	p_{\tau,I}(Q,h) =\frac{\exp\bigl((v_I^\mathsf{T} Q^\mathsf{T} h)^2/\tau\bigr)}
	{\sum_{k=1}^n\exp\bigl((v_k^\mathsf{T} Q^\mathsf{T} h)^2/\tau\bigr)} \geq \frac{1}{n}.
\end{align*}
Thus $0\le\ell_\tau(Q)\le\log n$. A direct computation gives that
\begin{align*}
	 \E[Q]{\exp \lb \frac{\ell_\tau(Q)}{\log n} \rb } &=  \E[Q]{\exp \lb \lb 1- \frac{\ell_\tau(Q)}{\log n} \rb \cdot 0+ \frac{\ell_\tau(Q)}{\log n} \cdot 1\rb} \leq \E[Q]{\lb 1- \frac{\ell_\tau(Q)}{\log n} \rb \cdot e^0+ \frac{\ell_\tau(Q)}{\log n} \cdot e^1} \\
	 &\leq 1+ \frac{e \E[Q]{\ell_{\tau} (Q) } }{\log n}\leq \exp\left(\frac{e\E[Q]{\ell_{\tau} (Q)} }{\log n}\right),
\end{align*}
where the first inequality  follows from Jensen's inequality and the last inequality uses $1+x\le e^x$. We choose $\lambda=1/\log n$ so that $\lambda\ell_\tau(Q)\in[0,1]$.  Substituting this estimate into the Chernoff bound yields, for every $r>0$,
\begin{align*}
  \Pr{L_{\tau,T}(h)>r} &\leq \exp\lb -\frac{Tr}{\log n} \rb\exp\left(\frac{Te\E[Q]{\ell_{\tau} (Q)} }{\log n}\right)=\exp\left(-\frac{T}{\log n}
    \bigl(r-e \E[Q]{\ell_{\tau} (Q)} \bigr)\right). \numberthis \label{pro1}
\end{align*}

For a given $Q$, let $s_j(Q)=(v_j^\mathsf{T} Q^\mathsf{T} h)^2$ and $I=i_Q(h)$. Since $s_I(Q)\ge s_j(Q)$ for every $j$, the inequality $\log(1+u)\le u$ for $u\ge0$ gives
\begin{align*}
  \ell_\tau(Q)
  &=\log\left(1+\sum_{j\ne I}e^{-(s_I(Q)-s_j(Q))/\tau}\right)\le\sum_{j\ne I}e^{-|s_I(Q)-s_j(Q)|/\tau}
  \le\sum_{i<j}e^{-|s_i(Q)-s_j(Q)|/\tau}.
\end{align*}
For each $Q$, the last sum includes every unordered pair containing the winning index. It therefore suffices to bound the mean of each term for fixed $i<j$. Integrating the exponential from $|s_i(Q)-s_j(Q)|$ to infinity and applying Tonelli's theorem gives
\begin{align*}
  \E[Q]{e^{-|s_i(Q)-s_j(Q)|/\tau}}
  =\frac1\tau\int_0^\infty e^{-s/\tau}\Pr[Q]{|s_i(Q)-s_j(Q)|\le s}\,ds. \numberthis\label{int1}
\end{align*}
Let 
\begin{align*}
	e_-:=\frac{v_i-v_j}{\|v_i - v_j\|_2},
	\quad
	e_+:=\frac{v_i+v_j}{\|v_i + v_j\|_2}.
\end{align*}
For each pair $i<j$, one has
\begin{align*}
		|s_i(Q)-s_j(Q)| &=|(h^\mathsf{T} Qv_i)^2-(h^\mathsf{T} Qv_j)^2|\\
		&=|\bigl(h^\mathsf{T} Q(v_i-v_j)\bigr) \bigl(h^\mathsf{T} Q(v_i+v_j)\bigr)|\\
		&= \|v_i - v_j \|_2 \cdot \|v_i + v_j \|_2 \cdot |(h^\mathsf{T} Qe_{-})(h^\mathsf{T} Qe_{+})|\\
		&=2\sqrt{1-(v_i^\mathsf{T} v_j)^2}|(h^\mathsf{T} Qe_-)(h^\mathsf{T} Qe_+)|\\
		&\ge2\sqrt{1-\mu_0^2} |(h^\mathsf{T} Qe_-)(h^\mathsf{T} Qe_+)|,
\end{align*}
where the last line follows from Assumption~\ref{ass:codebook}. To bound the probability that this product is small, we estimate each of its two factors near zero. By Haar invariance, $Qe_-$ and $Qe_+$ are each uniform on $\mathbb S^{d-1}$. For a uniform point $U$ on $\mathbb S^{d-1}$ and any $a\ge0$, we have
\begin{align*}
	\Pr[U]{|h^\mathsf{T} U|\le a}\le\min\{1,2\sqrt d\,a\}.
\end{align*}
Rotational invariance and the Gaussian representation of the uniform distribution on the sphere give
\begin{align*}
  \Pr[U]{|h^\mathsf{T} U|\le a}
  =\Pr[G]{\frac{|G_1|}{\sqrt{G_1^2+R^2}}\le a},
\end{align*}
where $G_1,\ldots,G_d$ are independent standard Gaussian variables and
$R=(G_2^2+\cdots+G_d^2)^{1/2}$. For $0\le a\le1/2$, rearranging the
inequality inside the event and conditioning on $R$ yield
\begin{align*}
  \Pr[U]{|h^\mathsf{T} U|\le a}
  &=\E[R]{\Pr[G_1]{|G_1|\le aR/\sqrt{1-a^2}\mid R}}\le\sqrt{\frac2\pi}\frac{a}{\sqrt{1-a^2}}\E[R]{R}
  \le2\sqrt d\,a.
\end{align*}
The first inequality uses independence of $G_1$ and $R$ and the bound
$1/\sqrt{2\pi}$ on the standard Gaussian density. The last inequality
uses $a\le1/2$ and
$\E[R]{R}\le\sqrt{\E[R]{R^2}}=\sqrt{d-1}$.
For $a>1/2$, the same bound follows from
$\Pr[U]{|h^\mathsf{T} U|\le a}\le1\le2\sqrt d\,a$. Combining the two cases with the bound by $1$ gives the stated estimate for every $a\ge0$.

Applying this estimate to $Qe_-$ and $Qe_+$ and using the union bound gives, for $s\ge0$,
\begin{align*}
	\Pr[Q]{|s_i(Q)-s_j(Q)|\le s} &\leq \Pr[Q]{2\sqrt{1-\mu_0^2} |(h^\mathsf{T} Qe_-)(h^\mathsf{T} Qe_+)| \leq s}\\
	&\leq \Pr[Q]{ |h^\mathsf{T} Qe_-| \leq \lb \frac{s}{2\sqrt{1-\mu_0^2}}\rb^{1/2} } + \Pr[Q]{ |h^\mathsf{T} Qe_+| \leq \lb \frac{s}{2\sqrt{1-\mu_0^2}}\rb^{1/2} }\\
	&\leq 4\sqrt d\left(\frac{s}{2\sqrt{1-\mu_0^2}}\right)^{1/2}\\
	&=\frac{2\sqrt{2d}}{(1-\mu_0^2)^{1/4}}\sqrt s.
\end{align*}
Substituting the pairwise bound into \eqref{int1} and using $\int_0^\infty e^{-u}\sqrt u\,du=\sqrt\pi/2$ yields
\begin{align*}
  \E[Q]{e^{-|s_i(Q)-s_j(Q)|/\tau}}
  &\le\frac{2\sqrt{2d}}{(1-\mu_0^2)^{1/4}}\frac1\tau\int_0^\infty e^{-s/\tau}\sqrt s\,ds
  =\frac{\sqrt{2\pi d\tau}}{(1-\mu_0^2)^{1/4}}.
\end{align*}
Summing over the $\binom n2$ unordered pairs and using $\binom n2\sqrt{2\pi}\le 2n^2$ gives
\begin{align*}
  \E[Q]{\ell_\tau(Q)}
  \le\binom n2\frac{\sqrt{2\pi d\tau}}{(1-\mu_0^2)^{1/4}}
  \le\frac{2n^2\sqrt{d\tau}}{(1-\mu_0^2)^{1/4}}. \numberthis\label{ex1}
\end{align*}

To obtain failure probability $\delta$, take
\begin{align*}
  r=e\,\E[Q]{\ell_\tau(Q)}
    +\frac{\log n}{T}\log\frac1\delta
\end{align*}
in \eqref{pro1}. Thus $L_{\tau,T}(h)\le r$ with probability at least
$1-\delta$. Substituting \eqref{ex1} yields the stated bound.
\end{proof}

\subsection{Proof of Theorem~\ref{thm:softmax-recovery}}\label{sec:proof:thm:softmax-recovery}

\paragraph{High-probability bound.}
Fix a deterministic $\tau>0$ and $h\in\mathbb S^{d-1}$.
By Theorem~\ref{thm:label-disagreement} and the diameter of the
sphere modulo sign,
\begin{align*}
  d_{\pm}(\widehat h_{\mathrm{soft}},h)
  \le\min\{\sqrt2,\pi q(\widehat h_{\mathrm{soft}},h)\}.
\end{align*}
Conditional on the observed designs, $q(\widehat h_{\mathrm{soft}},h)$ is the
disagreement probability for an independent Haar design $Q$. To bound
it, apply Lemma~\ref{lem:uniform-disagreement-bound} with failure
probability $\delta/2$. Its bound holds for every candidate on the same
event, so it applies to $\widehat h_{\mathrm{soft}}$ and gives
\begin{align*}
  q(\widehat h_{\mathrm{soft}},h)
  &\le4\widehat q_T(\widehat h_{\mathrm{soft}},h)
    +\frac CT\left[d\log\left(e\left(1+\frac{Tn}{d}\right)\right)
      +\log\frac4\delta\right]\\
  &\le\frac{4L_{\tau,T}(h)}{\log 2}
    +\frac CT\left[d\log\left(e\left(1+\frac{Tn}{d}\right)\right)
      +\log\frac4\delta\right].
\end{align*}
The second inequality uses Lemma~\ref{lem:disagreement-loss-bound}
and the minimizing property $L_{\tau,T}(\widehat h_{\mathrm{soft}})\le L_{\tau,T}(h)$.
Lemma~\ref{lem:truth-loss-bound}, also with failure probability
$\delta/2$, gives
\begin{align*}
  L_{\tau,T}(h)
  \le\frac{2e\,n^2\sqrt{d\tau}}{(1-\mu_0^2)^{1/4}}
      +\frac{\log n}{T}\log\frac2\delta.
\end{align*}
Both events hold with probability at least $1-\delta$ by the union
bound. Substituting the last inequality into the disagreement bound and
using $1+\log n=\log(en)$ gives the asserted distance bound.

\paragraph{Expected error.}
For any measurable global minimizer, Lemma~\ref{lem:disagreement-loss-bound} and global optimality give $\widehat q_T(\widehat h_{\mathrm{soft}},h)\le L_{\tau,T}(h)/\log2$. The expected empirical loss at $h$ equals the mean loss for one independent Haar design. Substitution of \eqref{ex1} into \eqref{eq:expected-disagreement} therefore yields
\begin{align*}
  \E[h]{q(\widehat h_{\mathrm{soft}},h)}
  &\le \frac4{\log2}\E[h]{L_{\tau,T}(h)}+\frac{Cd}{T}\log \left(e\left(1+\frac{Tn}{d}\right)\right)\\
  &\le \frac{8n^2\sqrt{d\tau}}{(\log2)(1-\mu_0^2)^{1/4}}
     +\frac{Cd}{T}\log \left(e\left(1+\frac{Tn}{d}\right)\right).
  \numberthis\label{eq:expected-softmax-disagreement}
\end{align*}
Applying $d_\pm\le\pi q$ and $d_\pm\le\sqrt2$ and taking the supremum over $h$ proves the expected-error bound for every deterministic $\tau>0$.

\subsection{Proof of Theorem~\ref{thm:minimax-information-lower}}
\label{sec:proof:thm:minimax-information-lower}

\paragraph{Lower bound via mutual information.}
Let $\{h_1,\ldots,h_M\}\subseteq\mathbb S^{d-1}$ be a finite
$2\Delta$-packing under $d_{\pm}$, where $M\ge2$ and $\Delta>0$, so that
\begin{align*}
  d_{\pm}(h_j,h_k)\ge2\Delta,\quad j\ne k.
\end{align*}
Let $J$ be uniformly distributed on $\{1,\ldots,M\}$, independently of
the designs. Conditional on $J=j$, the observations
are $\mathcal{D}_T=(Q_1,I_1,\ldots,Q_T,I_T)$ with independent Haar designs $Q_t$
and $I_t=i_{Q_t}(h_j)$. Expectations and probabilities below include
the randomness of $J$, the designs, and any independent random seed
used by the estimator.

First, since the candidate directions are $2\Delta$-separated under $d_\pm$,
the standard reduction from estimation to multiple hypothesis testing
and Fano's inequality \cite[Sections 16.2 and 16.5]{scarlett2019fano} yield
\begin{align*}
  \mathcal R_T
  \ge\Delta\left(
    1-\frac{\mathsf I(J;\mathcal{D}_T)+\log2}{\log M}
  \right),
\end{align*}
where $\mathsf I(J;\mathcal{D}_T)$ denotes mutual information. For a randomized
estimator, applying Fano's inequality after adjoining its independent
seed to $\mathcal{D}_T$ gives the same bound, since this does not change the
mutual information with $J$. It remains to construct the packing and
bound $\mathsf I(J;\mathcal{D}_T)$ relative to $\log M$.

\paragraph{Construction of a local packing.}
Set $m=d-1$ and fix a deterministic center $h_0\in\mathbb S^{d-1}$,
independently of the observations. For a radius $0<r<1/4$, to be
chosen later, we construct candidates satisfying
\begin{align*}
  M\ge8^m,\quad
  \theta(h_j,h_0)\le r,\quad
  d_{\pm}(h_j,h_k)\ge\frac r{16}\quad(j\ne k).
\end{align*}
The cardinality and separation provide the quantities needed in the
Fano bound, while localization near $h_0$ will allow us to control
the information carried by the labels.

Choose orthonormal coordinates in which $h_0=(1,0)$, and let
$B_m(s)=\{u\in\mathbb R^m:\|u\|_2\le s\}$. Take a maximal
$r/16$-separated set $\{u_1,\ldots,u_M\}$ in $B_m(r/2)$.
Compactness ensures that such a finite maximal set exists. By
maximality, the balls of radius $r/16$ centered at the $u_j$ cover
$B_m(r/2)$. Comparing their $m$-dimensional volumes gives
\begin{align*}
  \operatorname{vol}_m(B_m(r/2))
  &\le M\operatorname{vol}_m(B_m(r/16)),\quad M\ge\left(\frac{r/2}{r/16}\right)^m=8^m.
\end{align*}
Lift these points to the sphere by setting
\begin{align*}
  h_j=\bigl(\sqrt{1-\|u_j\|_2^2},u_j\bigr),
  \quad 1\le j\le M.
\end{align*}
Since $\|u_j\|_2\le r/2<1/2$ and $\arcsin s\le2s$ for
$0\le s\le1/2$, each candidate satisfies
\begin{align*}
  \theta(h_j,h_0)=\arcsin\|u_j\|_2
  \le2\|u_j\|_2\le r.
\end{align*}
For distinct $j,k$, both possible signs in the projective distance
are controlled by
\begin{align*}
  \|h_j-h_k\|_2
  &\ge\|u_j-u_k\|_2\ge\frac r{16},\\
  \|h_j+h_k\|_2
  &\ge\sqrt{1-\|u_j\|_2^2}+\sqrt{1-\|u_k\|_2^2}
  \ge2\sqrt{1-r^2/4}>\frac r{16}.
\end{align*}
Thus $d_{\pm}(h_j,h_k)\ge r/16$, completing the construction.
With these candidates, the preceding Fano bound applies with
$\Delta=r/32$ and $\log M\ge m\log8$, yielding
\begin{align*}
  \mathcal R_T\ge\frac r{32}\left(
    1-\frac{\mathsf I(J;\mathcal{D}_T)+\log2}{m\log8}
  \right).
\end{align*}

\paragraph{Control of the mutual information.}
We first reduce the mutual information to the conditional entropy of
a single label. Write $\mathsf H$ for Shannon entropy with natural
logarithms. Write $Q_{1:T}=(Q_1,\ldots,Q_T)$ and $I_{1:T}=(I_1,\ldots,I_T)$. Since $\mathcal{D}_T$ records both vectors, adding and subtracting $\mathsf H(J\mid Q_{1:T})$ gives the mutual information chain rule in the form
\begin{align*}
  \mathsf I(J;\mathcal{D}_T)
  &=\mathsf H(J)-\mathsf H(J\mid Q_{1:T},I_{1:T})\\
  &=\bigl[\mathsf H(J)-\mathsf H(J\mid Q_{1:T})\bigr]
    +\bigl[\mathsf H(J\mid Q_{1:T})-\mathsf H(J\mid Q_{1:T},I_{1:T})\bigr]\\
  &=\mathsf I(J;Q_{1:T})+\mathsf I(J;I_{1:T}\mid Q_{1:T}).
\end{align*}
The first term vanishes because $J$ is independent of $Q_{1:T}$. By symmetry of conditional mutual information, the second term can be expressed in terms of the label entropies,
\begin{align*}
  \mathsf I(J;I_{1:T}\mid Q_{1:T})
  &=\mathsf H(I_{1:T}\mid Q_{1:T})-\mathsf H(I_{1:T}\mid J,Q_{1:T}).
\end{align*}
Given $J$ and $Q_{1:T}$, each $I_t=i_{Q_t}(h_J)$ is determined by the prescribed tie-breaking rule, so $\mathsf H(I_{1:T}\mid J,Q_{1:T})=0$. Applying the entropy chain rule to the remaining term yields
\begin{align*}
  \mathsf I(J;\mathcal{D}_T)
  &=\mathsf H(I_1,\ldots,I_T\mid Q_1,\ldots,Q_T)=\sum_{t=1}^T
    \mathsf H(I_t\mid I_1,\ldots,I_{t-1},Q_1,\ldots,Q_T)\\
  &\le\sum_{t=1}^T\mathsf H(I_t\mid Q_t)
  =T\mathsf H(I\mid Q),
\end{align*}
where $Q$ is a Haar design independent of $J$, and $I=i_Q(h_J)$.
The inequality uses that conditioning reduces entropy; it does not
require the labels to be independent after averaging over $J$.

To bound $\mathsf H(I\mid Q)$, compare $I$ with the baseline label
$i_Q(h_0)$ and define
\begin{align*}
  \alpha_Q:=\Pr[J]{i_Q(h_J)\ne i_Q(h_0)\mid Q},
  \quad \bar\alpha:=\E[Q]{\alpha_Q}.
\end{align*}
Given $Q$, the indicator of disagreement with the baseline has binary
entropy $h_b(\alpha_Q)$, where
$h_b(s)=-s\log s-(1-s)\log(1-s)$ and $0\log0=0$.
When this indicator is zero, the label is determined; otherwise it
has at most $n-1$ possible values. The entropy chain rule, concavity
of $h_b$, and $h_b(s)\le s\log(e/s)$ therefore yield
\begin{align*}
  \mathsf H(I\mid Q)
  &\le\E[Q]{h_b(\alpha_Q)}+\bar\alpha\log(n-1)\le h_b(\bar\alpha)+\bar\alpha\log(n-1)\le\bar\alpha\log\frac{en}{\bar\alpha},
\end{align*}
with the last expression interpreted as zero when $\bar\alpha=0$.

It remains to control $\bar\alpha$ using the localization of the
candidates. Theorem~\ref{thm:label-disagreement} gives
\begin{align*}
  \bar\alpha
  &=\frac1M\sum_{j=1}^M q(h_j,h_0)
  \le\frac{\kappa r}{\pi}.
\end{align*}
Since $s\mapsto s\log(en/s)$ is increasing on $[0,1]$ for $n\ge2$,
the preceding estimates imply, whenever $\kappa r/\pi<1$,
\begin{align*}
  \mathsf I(J;\mathcal{D}_T)
  \le\frac{T\kappa r}{\pi}
    \log\frac{en\pi}{\kappa r}.
\end{align*}

\paragraph{Choice of the radius.}
To make the parenthetical factor in the Fano bound at least $1/2$,
it suffices to ensure $\mathsf I(J;\mathcal{D}_T)\le m/10$, since $m\ge1$ and
\begin{align*}
  1-\frac{m/10+\log2}{m\log8}
  \ge1-\frac{1/10+\log2}{\log8}>\frac12.
\end{align*}
The mutual information bound suggests choosing
\begin{align*}
  L:=\log(enT/d),\quad
  r:=\frac{d}{100\,\kappa T L}.
\end{align*}
Because $T\ge d-1\ge d/2$, $n\ge2$, and $\kappa\ge2$, we have $L\ge1$,
$0<r\le1/100<1/4$, and
\begin{align*}
  \frac{\kappa r}{\pi}
  =\frac{d}{100\pi T L}\le\frac1{50\pi}<1.
\end{align*}
Thus both the local construction and the mutual information bound
apply. Substitution gives
\begin{align*}
  \mathsf I(J;\mathcal{D}_T)
  &\le\frac{d}{100\pi L}
    \left[L+\log(100\pi L)\right]\le\frac{d}{100\pi}
    \left[1+\log(100\pi)+\frac1e\right]
  <\frac d{20}\le\frac m{10},
\end{align*}
where we used $L\ge1$, $(\log L)/L\le1/e$, and $m=d-1\ge d/2$.
The Fano bound therefore yields
\begin{align*}
  \mathcal R_T
  \ge\frac r{64}
  =\frac{d}{6400\,\kappa T\log(enT/d)}.
\end{align*}
Applying Lemma~\ref{lem:kappa-bounds} to the last expression gives
the explicit lower bound in the theorem.

\section{Proofs for Section~\ref{sec:main03}}
\label{sec:proof:main03}

\subsection{Proof of Lemma~\ref{lem:covering-radius-disagreement}}\label{sec:proof:lem:covering-radius-disagreement}
To prove Lemma~\ref{lem:covering-radius-disagreement}, we need to control
how much a Haar projection can reduce the projective angle between
two fixed directions. The following lemma shows that, with probability
at least $1/8$, the projected angle is at least a fixed small fraction of
the original angle. For nonzero vectors \(u,v\), define \(\theta(u,v)=\theta(u/\|u\|_2,v/\|v\|_2)\).
\begin{lemma}
\label{lem:projected-angle}
	Assume $2\le p\le d$. Let $x,h\in\mathbb S^{d-1}$ be fixed, and let $Q$ be Haar distributed on $\St(d,p)$. Then $Q^\mathsf{T} x$ and $Q^\mathsf{T} h$ are nonzero almost surely, and the projective angle between their normalized directions satisfies
	\begin{align*}
		\Pr[Q]{\theta(Q^\mathsf{T} x,Q^\mathsf{T} h)\ge \frac{2}{\pi\sqrt{128}}\,\theta(x,h)}
		\ge \frac18.
	\end{align*}
\end{lemma}

\begin{proof}
	For any fixed unit vector $u$, the vector $Q^\mathsf{T} u$ has the law of the first $p$ coordinates of a uniform point on $\mathbb S^{d-1}$. Thus $Q^\mathsf{T} x$ and $Q^\mathsf{T} h$ are nonzero almost surely. Write $t=\theta(x,h)$. If $t=0$, the claimed event has probability one. If $p=d$, the orthogonal map $Q^\mathsf{T}$ preserves the angle exactly. We may therefore assume that $t>0$ and $p<d$.
	
	To bound the projected angle from below, we express its sine in terms of the component of $Q^\mathsf{T} x$ perpendicular to $Q^\mathsf{T} h$. Since projective angles are invariant under a change of sign, choose the sign of $x$ so that $x^\mathsf{T} h=\cos t$ and set $w =(x-(\cos t)h)/\sin t$. A simple computation yields that
	\begin{align*}
		h^\mathsf{T} w=0, \quad \|w\|_2^2=\frac{1-\cos^2 t }{\sin^2 t}=1.
	\end{align*}
	Applying $Q^\mathsf{T}$ to $x=(\cos t)h+(\sin t)w$ and subtracting the component along $Q^\mathsf{T} h$ gives
	\begin{align*}
		Q^\mathsf{T} x-\frac{\langle Q^\mathsf{T} x,Q^\mathsf{T} h\rangle}{\|Q^\mathsf{T} h\|_2^2}Q^\mathsf{T} h
		&=  (\sin t) \cdot Z, \text{ where }Z= Q^\mathsf{T} w-\frac{\langle Q^\mathsf{T} w,Q^\mathsf{T} h\rangle}{\|Q^\mathsf{T} h\|_2^2}Q^\mathsf{T} h.
	\end{align*}
	Hence
	\begin{align*}
		\sin\theta(Q^\mathsf{T} x,Q^\mathsf{T} h)=\frac{\sin t}{\|Q^\mathsf{T} x\|_2} \twonorm{Z}.
	\end{align*}
	
	To estimate $\|Z\|_2$ from below, we identify its law with that of a projection length in $h^\perp$. By rotational invariance, take $h=e_1$ and write $w=(0,\bar w^\mathsf{T})^\mathsf{T}$ with $\|\bar w\|_2=1$. In these coordinates, partition $Q$ as
	\begin{align*}
		Q=\begin{pmatrix}a^\mathsf{T}\\B\end{pmatrix},\quad
		a=Q^\mathsf{T} h\in\mathbb R^p,\quad B\in\mathbb R^{(d-1)\times p}.
	\end{align*}
	Since $Q^\mathsf{T} w=B^\mathsf{T}\bar w$, we have 
	\begin{align*}
		Z = B^\mathsf{T}\bar w- \frac{\langle B^\mathsf{T}\bar w,a\rangle}{\|a\|^2}a = { \left(I_p-\frac{aa^\mathsf{T}}{\|a\|^2}\right)B^\mathsf{T}\bar w. }
	\end{align*}
	Choose an orthonormal basis of $a^\perp$ by a fixed measurable rule depending only on $a$, and let $C\in\mathbb R^{p\times(p-1)}$ have these basis vectors as columns. The projector onto $a^\perp$ is $CC^\mathsf{T}$, so $Z=C(BC)^\mathsf{T}\bar w$. Since $C^\mathsf{T} C=I_{p-1}$, it follows that $\|Z\|_2=\|(BC)^\mathsf{T}\bar w\|_2$. Moreover, $Q^\mathsf{T} Q=I_p$ gives $B^\mathsf{T} B=I_p-aa^\mathsf{T}$, and $C^\mathsf{T} a=0$ yields
	\begin{align*}
		(BC)^\mathsf{T} BC=C^\mathsf{T}(I_p-aa^\mathsf{T})C=I_{p-1}.
	\end{align*}
	For each fixed $R\in O(d-1)$, left multiplication of $Q$ by $\operatorname{diag}(1,R)$ sends $(a,B)$ to $(a,RB)$ and preserves their joint law. Since $C$ depends only on $a$, the same transformation sends $BC$ to $RBC$. Thus the law of $BC$ on $\St(d-1,p-1)$ is invariant under left multiplication by every $R\in O(d-1)$ and hence is the Haar probability measure. In particular, $BC$ has the law of the first $p-1$ columns of a Haar orthogonal matrix in $O(d-1)$. The transpose of that matrix sends the fixed unit vector $\bar w$ to a uniform point on $\mathbb S^{d-2}$, so $\|Z\|_2^2$ has the law of the sum of its first $p-1$ squared coordinates.
	
	Applying the lower-tail estimate of Dasgupta and Gupta~\cite[Lemma~2.2(a)]{dasgupta2003elementary} with projection dimension $p-1$, ambient dimension $d-1$, and $\beta=1/4$ gives
	\begin{align*}
		\Pr[Q]{\|Z\|_2^2\le\frac{p-1}{4(d-1)}}
		\le \exp\left(\frac{p-1}{2}\left(\frac34-\log 4\right)\right)
		\le \frac{e^{3/8}}{2}<\frac{13}{16}.
	\end{align*}
	Thus $\|Z\|_2^2\ge(p-1)/(4(d-1))$ with probability at least $3/16$. For the denominator, each column of $Q$ is uniform on $\mathbb S^{d-1}$, so its squared inner product with $x$ has mean $1/d$. Summing over the columns gives $\E[Q]{\|Q^\mathsf{T} x\|_2^2}=p/d$, and Markov's inequality gives $\Pr[Q]{\|Q^\mathsf{T} x\|_2^2>16p/d}\le 1/16$. By the union bound,
	\begin{align*}
		\mathbb P\left(
		\|Z\|^2\ge\frac{p-1}{4(d-1)},
		\ \|Q^\mathsf{T} x\|^2\le\frac{16p}{d}
		\right)
		&=
		\mathbb P\left(
		\|Z\|^2\ge\frac{p-1}{4(d-1)}
		\right)
		-
		\mathbb P\left(
		\|Z\|^2\ge\frac{p-1}{4(d-1)},
		\ \|Q^\mathsf{T} x\|^2>\frac{16p}{d}
		\right)\\
		&\ge
		\mathbb P\left(
		\|Z\|^2\ge\frac{p-1}{4(d-1)}
		\right)
		-
		\mathbb P\left(
		\|Q^\mathsf{T} x\|^2>\frac{16p}{d}
		\right)\\
		&\quad\ge
		\frac3{16}-\frac1{16}
		=\frac18.
	\end{align*}
	On this event,
	\begin{align*}
		\theta(Q^\mathsf{T} x,Q^\mathsf{T} h)
		&\ge \sin\theta(Q^\mathsf{T} x,Q^\mathsf{T} h)
		\ge \sin t\sqrt{\frac{d(p-1)}{64p(d-1)}}
		\ge \frac{\sin t}{\sqrt{128}}
		\ge \frac{2t}{\pi\sqrt{128}},
	\end{align*}
	where we used $(p-1)/p\ge 1/2$, $d/(d-1)\ge 1$, and $\sin t\ge 2t/\pi$ for $t\in[0,\pi/2]$.
\end{proof}



\begin{proof}[Proof of Lemma~\ref{lem:covering-radius-disagreement}]
Recall that
\begin{align*}
	q(x,h) =f(\theta(x,h)) =  \E[Z,W]{q_{Z,W}(\theta(x,h))}.
\end{align*}
By Theorem~\ref{thm:label-disagreement}, $f: [0, \pi/2] \rightarrow [0,1]$ is nondecreasing and concave, with $f(0)=0$. Since $p\ge2$ and the codebook contains finitely many lines, $\rho>0$. Fix $s\in(0,\pi/2]$, to be chosen later. If $\theta(x,h)\le s$, then $\theta(x,h)/s\in[0,1]$. It can be seen that
\begin{align*}
	q(x,h)
	&= f\left(\frac{\theta(x,h)}{s}\,s
	+\left(1-\frac{\theta(x,h)}{s}\right)0\right)\ge \frac{\theta(x,h)}{s}f(s)
	+\left(1-\frac{\theta(x,h)}{s}\right)f(0)
	= \frac{\theta(x,h)}{s}f(s),
\end{align*}
where the inequality is due to the concavity of $f$ and the last equality uses $f(0)=0$. If $\theta(x,h)\ge s$, monotonicity gives $q(x,h)=f(\theta(x,h))\ge f(s)$. Combining the two cases yields
\begin{align*}
	q(x,h)\ge f(s)\min\left\{\frac{\theta(x,h)}{s},1\right\}.
\end{align*}
We seek an angle $s$ proportional to $\rho$ for which $f(s)\ge 1/8$. Consider a design $Q$ for which $Q^\mathsf{T} x$ and $Q^\mathsf{T} h$ are nonzero. If $i_Q(x)=i_Q(h)=i$, the definition of the covering radius places both projected directions within projective angle $\rho$ of $v_i$. The triangle inequality then gives $\theta(Q^\mathsf{T} x,Q^\mathsf{T} h)\le 2\rho$. Consequently,
\begin{align*}
  \theta(Q^\mathsf{T} x,Q^\mathsf{T} h)>2\rho \quad\Longrightarrow\quad i_Q(x)\ne i_Q(h).
\end{align*}
It therefore suffices to find an angle $s$ at which the projected angle exceeds $2\rho$ with probability at least $1/8$.

By Lemma~\ref{lem:projected-angle} and the implication above, $f(s)\ge 1/8$ for any $s\in(0,\pi/2]$ such that $2s/(\pi\sqrt{128})>2\rho$. Since $C_0>\pi\sqrt{128}$, taking $s=C_0\rho$ gives $2s/(\pi\sqrt{128})>2\rho$. This choice satisfies $s\le\pi/2$ precisely when $\rho\le\pi/(2C_0)$, which leads to the following two cases.
\begin{itemize}
	\item[(i)] $0<\rho\le\pi/(2C_0)$. Here $s=C_0\rho$ lies in $(0,\pi/2]$. Fix a unit vector $w\perp h$ and set $x_s=(\cos s)h+(\sin s)w$, so that $\theta(x_s,h)=s$. Applying the preceding argument to this pair gives
\begin{align*}
	f(s)=q(x_s,h)&=\Pr[Q]{i_Q(x_s)\ne i_Q(h)}\ge \Pr[Q]{\theta(Q^\mathsf{T} x_s,Q^\mathsf{T} h)\ge \frac{2C_0\rho}{\pi\sqrt{128}}}\ge \frac18.
\end{align*}
Substituting this estimate into the bound obtained from concavity and monotonicity gives
\begin{align*}
	q(x,h)\ge f(s)\min\left\{\frac{\theta(x,h)}{s},1\right\}
	\ge \frac18\min\left\{\frac{\theta(x,h)}{C_0\rho},1\right\}.
\end{align*}

\item[(ii)] $\rho>\pi/(2C_0)$. Here $C_0\rho>\pi/2\ge\theta(x,h)$, so the minimum in the claimed bound equals $\theta(x,h)/(C_0\rho)$. Since $8C_0\rho>4\pi$, Theorem~\ref{thm:label-disagreement} gives
\begin{align*}
	q(x,h)\ge \frac{\theta(x,h)}{\pi}
	\ge \frac{\theta(x,h)}{8C_0\rho}
	=\frac18\min\left\{\frac{\theta(x,h)}{C_0\rho},1\right\},
\end{align*}
which establishes the claimed bound in the second case.
\end{itemize}

\end{proof}
\subsection{Proof of Theorem~\ref{thm:covering-radius-recovery}}\label{sec:proof:thm:covering-radius-recovery}
We first prove the high-probability bounds. Applying Lemma~\ref{lem:covering-radius-disagreement} with its geometric constant equal to  $2\pi\sqrt{128}$ gives
\begin{align*}
  q(x,h)\ge\frac18\min\left\{\frac{\theta(x,h)}{2\pi\sqrt{128}\,\rho},1\right\}.
\end{align*}
If $q(x,h)<1/8$, the minimum is strictly less than one and hence equals $\theta(x,h)/(2\pi\sqrt{128}\,\rho)$. Thus $q(x,h)\ge\theta(x,h)/(16\pi\sqrt{128}\,\rho)$. Rearranging and using $2\sin(\theta(x,h)/2)\le\theta(x,h)$ gives
\begin{align*}
  d_\pm(x,h) = 2\sin(\theta(x,h)/2) \le\theta(x,h)\le16\pi\sqrt{128}\,\rho\,q(x,h).
\end{align*}
For fixed $h$, apply the high-probability disagreement bounds obtained in the proofs of Theorems~\ref{thm:consistency-radius} and~\ref{thm:softmax-recovery}, with \(\tau\) as in \eqref{eq:comparison-temperature} for the softmax estimator. Under the respective sample size conditions, the confidence term in each bound is at most $C/C_0$, and the common term satisfies
\begin{align*}
	\frac{d}{T}\log \left(e\left(1+\frac{Tn}{d}\right)\right)
	\le \frac{2}{C_0}+\frac{1}{\sqrt{C_0}}.
\end{align*}
Thus, for $C_0$ sufficiently large, the corresponding disagreement bound is strictly less than $1/8$ on its event of probability at least $1-\delta$. Substituting each bound into the preceding distance inequality proves parts (i) and (ii), respectively.

Second, we bound the expected error for each estimator. Fix $h$ and let $\widehat h$ be either estimator under its corresponding sample size condition. Set $A=\{q(\widehat h,h)<1/8\}$. The preceding high-probability bound gives $\Pr[h]{A^c}\le\delta$. On $A$, Lemma~\ref{lem:covering-radius-disagreement} gives $d_\pm(\widehat h,h)\le C\rho\,q(\widehat h,h)$, while on $A^c$ we use $d_\pm(\widehat h,h)\le\sqrt2$. Splitting the expectation over these two events gives
\begin{align*}
  \E[h]{d_\pm(\widehat h,h)}
  &=\E[h]{d_\pm(\widehat h,h)\mathbf1_A}+\E[h]{d_\pm(\widehat h,h)\mathbf1_{A^c}}\le C\rho\,\E[h]{q(\widehat h,h)\mathbf1_A}+\sqrt2\,\Pr[h]{A^c}\\
  &\le C\rho\,\E[h]{q(\widehat h,h)}+\sqrt2\,\delta.
\end{align*}
For an empirically consistent estimate, apply \eqref{eq:expected-disagreement} with zero empirical disagreement. For softmax, use \eqref{eq:expected-softmax-disagreement} at the temperature in \eqref{eq:comparison-temperature}, for which the temperature-dependent term is of order $d/T$. Taking $\delta=\rho d/T$ gives the stated expected-error bound,
uniformly in $h$.

\subsection{Proof of Corollary~\ref{cor:best-packing-risk}}
\label{sec:proof:cor:best-packing-risk}

We first show that one can choose a Grassmannian best packing with covering radius $\rho\le \pi n^{-1/(p-1)}$.

\begin{lemma}
\label{lem:best-packing-cover}
For every $p\ge2$ and $n\ge2$, there exists a Grassmannian best packing $\mathcal V$ of $n$ lines in $\mathbb R^p$ whose covering radius $\rho$ and minimum projective angle $\alpha=\arccos\mu$ satisfy
\begin{align*}
   n^{-1/(p-1)}\le\rho\le\alpha\le \pi n^{-1/(p-1)}.
\end{align*}
\end{lemma}

	\begin{proof}	
		Apply \cite[Theorem~1]{bondarenko2012mesh} to the space of lines through the origin in $\mathbb R^p$, equipped with the projective angle $\arccos|\langle u,v\rangle|$ between lines represented by unit vectors $u$ and $v$. Since this space is infinite for $p\ge2$, the theorem gives a Grassmannian best packing of $n$ lines whose covering radius $\rho$ does not exceed its minimum projective angle $\alpha$.
		
		To bound $\alpha$ from above and $\rho$ from below, choose a unit representative $v_i$ from each line and consider the $2n$ points $\pm v_i$ on $\mathbb S^{p-1}$. Their pairwise spherical distances are at least $\alpha$, so the open caps of angular radius $\alpha/2$ centered at these points are disjoint. By the definition of the projective covering radius $\rho$, every point on the sphere lies within spherical distance $\rho$ of at least one of the $2n$ centers. Thus the closed caps of angular radius $\rho$ cover the sphere. Let $A_p(r)$ denote the normalized area of a spherical cap of angular radius $r$. Disjointness and coverage give, respectively,
		\begin{align*}
			2nA_p(\alpha/2)\le 1,
			\quad
			1\le 2nA_p(\rho).
		\end{align*}
		
		To use these inequalities, we estimate the cap area uniformly in $p$. By the spherical cap area formula \cite[Eq.~(24)]{bajwa2012coherence} and symmetry, for $0<r\le\pi/2$ we have
		\begin{align*}
			2A_p(r)
			=\frac{\int_0^r\sin^{p-2}t\,dt}{\int_0^{\pi/2}\sin^{p-2}t\,dt}.
		\end{align*}
		For the lower bound, substituting $t=(2r/\pi)u$ in the numerator gives
		\begin{align*}
			2A_p(r)= \frac{2r}{\pi}
			\frac{\int_0^{\pi/2}\sin^{p-2}\bigl((2r/\pi)u\bigr)\,du}
			{\int_0^{\pi/2}\sin^{p-2}t\,dt} \ge \frac{2r}{\pi}\left(\frac{2r}{\pi}\right)^{p-2}
			\frac{\int_0^{\pi/2}\sin^{p-2}u\,du}
			{\int_0^{\pi/2}\sin^{p-2}t\,dt} 
			= \left(\frac{2r}{\pi}\right)^{p-1},
		\end{align*}
		where the inequality follows from $\sin((2r/\pi)u)\ge(2r/\pi)\sin u$ by concavity of sine on $[0,\pi/2]$. Taking $r=\alpha/2$ in the lower bound and using $2nA_p(\alpha/2)\le 1$, we obtain
		\begin{align*}
			n(\alpha/\pi)^{p-1}\le 2nA_p(\alpha/2)\le 1.
		\end{align*}
		For the upper bound, using $2t/\pi\le\sin t\le t$ on $[0,\pi/2]$, we obtain
		\begin{align*}
			2A_p(r)
			= \frac{\int_0^r\sin^{p-2}t\,dt}
			{\int_0^{\pi/2}\sin^{p-2}t\,dt} 
			\le \frac{\int_0^r t^{p-2}\,dt}
			{\int_0^{\pi/2}(2t/\pi)^{p-2}\,dt} 
			= \frac{r^{p-1}/(p-1)}{\pi/[2(p-1)]}
			= \frac{2}{\pi}r^{p-1}
			\le r^{p-1}.
		\end{align*}
		Taking $r=\rho$ in the upper bound and using $1\le 2nA_p(\rho)$, we obtain $1\le n\rho^{p-1}$. Thus we complete the proof.
		
	\end{proof}

\begin{proof}[Proof of Corollary~\ref{cor:best-packing-risk}]
	Choose a Grassmannian best packing as in Lemma~\ref{lem:best-packing-cover}, and let $\mathcal V$ consist of one unit representative from each line. Its covering radius $\rho$ and minimum projective angle $\alpha$ satisfy
	\begin{align*}
		n^{-1/(p-1)}\le \rho\le \alpha\le \pi n^{-1/(p-1)}.
	\end{align*}
	In particular, Assumption~\ref{ass:codebook} holds with $\mu_0=\mu=\cos\alpha<1$. Take $C_0$ at least as large as the constant in Theorem~\ref{thm:covering-radius-recovery} and large enough that the stated sample size condition implies $T\ge 2d$.

    For the lower bound, the worst-case expected error of $\widehat h$ is at least the minimax risk $\mathcal R_T$. Since $T\ge d-1$, applying \eqref{eq:minimax-lower} with $\mu_0=\cos\alpha$ gives
    \begin{align*}
    	\sup_{h\in\mathbb S^{d-1}}\E[h]{d_\pm(\widehat h,h)}
    	&\ge\frac{c_0 d\sqrt{1-\cos\alpha}}{T\sqrt{\min\{p,\,\log(2n)\}}\,\log(enT/d)}
    	= \frac{\sqrt{2}\,c_0 d\sin(\alpha/2)}{T\sqrt{\min\{p,\,\log(2n)\}}\,\log(enT/d)}\\
    	&\ge \frac{\sqrt{2}\,c_0 d\,n^{-1/(p-1)}}{\pi T\sqrt{\min\{p,\,\log(2n)\}}\,\log(enT/d)},
    \end{align*}
    where the last inequality uses $\sin(\alpha/2)\ge\alpha/\pi$ and the bound $\alpha\ge n^{-1/(p-1)}$ from Lemma~\ref{lem:best-packing-cover}.
    
    For the upper bound, we have
    \begin{align*}
    	\sup_{h\in\mathbb S^{d-1}}\E[h]{d_\pm(\widehat h,h)}
    	\le \frac{C_1\rho d}{T}\log\Big(e\Big(1+\frac{Tn}{d}\Big)\Big)
    	\le \frac{C\,n^{-1/(p-1)}d}{T}\log\Big(e\Big(1+\frac{Tn}{d}\Big)\Big),
    \end{align*}
    where the first inequality follows from Theorem~\ref{thm:covering-radius-recovery} with $\delta=\rho d/T$, and the second uses $\rho\le\pi n^{-1/(p-1)}$ from Lemma~\ref{lem:best-packing-cover}. To verify the sample size conditions, choose $C_0$ sufficiently large that the stated condition implies $T\ge 2d$. Since $0<\rho\le\pi/2$, we have $0<\delta\le\pi/4<1$. By the stated sample size condition and the bound $\rho\ge n^{-1/(p-1)}$ from Lemma~\ref{lem:best-packing-cover}, we have
    \begin{align*}
    	T
    \ge C_0\log(en)\bigl[d+\log(4Tn^{1/(p-1)})\bigr]
    \ge C_0\log(en)\bigl[d+\log(4/\delta)\bigr]
    \ge C_0\bigl[d\log(en)+\log(2/\delta)\bigr],
    \end{align*}
    where the second inequality uses $\delta=\rho d/T$ and the last uses $\log(en)\ge1$. Thus the sample size conditions in both parts of Theorem~\ref{thm:covering-radius-recovery} hold.

\end{proof}

\section{Conclusion and future directions}\label{sec:conclusion}

This paper studies the recovery of a signal direction from maximum-intensity
indices under random projections. We show that, given sufficiently
many rounds, both empirically consistent estimators and global
minimizers of the softmax loss at the prescribed temperature attain
the minimax rate up to logarithmic factors in two codebook settings.
For codebooks with well-separated lines, the rate is $d/T$, while for
suitably chosen Grassmannian best packings of $n$ lines in
$\mathbb R^p$, it is $n^{-1/(p-1)}d/T$. The proofs combine geometric
estimates for label disagreement with symmetrization and a count of
disagreement patterns for the upper bounds, and with a mutual
information bound and Fano's inequality for the lower bound.


For clarity of exposition, this paper focuses on real-valued signals. We expect
that analogous recovery guarantees can be established for complex-valued
channels under Haar unitary designs, with recovery up to a global phase.
In higher complex dimensions, a label can occur on disjoint arcs of a
projective geodesic, so the geometric argument for label disagreement
should be adapted. Moreover, counting disagreement patterns requires
controlling the signs of quadratic polynomials in the real and imaginary
parts of the signal. We leave a detailed treatment of the complex case
to future work. Future work could also identify conditions under which iterative methods for minimizing the softmax loss attain the recovery rates established here and develop alternative computationally efficient algorithms with provable recovery guarantees. In addition, here we restrict our attention to the noiseless PMI model, which
isolates the effect of codebook quantization on direction recovery.
At finite signal-to-noise ratios, noise in the user's estimate of
the projected channel can change the reported index, particularly
when the two largest codeword gains are close. Another natural direction
is  to determine how
such errors affect the recovery rate.

\section*{Statement on the use of AI}

The problem studied in this paper arose from the authors' work on
downlink channel estimation, which is related to the authors' previous research on phase retrieval.
The authors formulated the recovery problem and identified the questions
to be addressed for codebooks with well-separated lines and for
codebooks with fine angular coverage.
The authors contributed initial ideas for the analysis, and Codex
(OpenAI, GPT6 Astra) prepared the first detailed drafts of the proofs. In particular,
Codex proposed the key formula relating the probability of label disagreement
to the projective angle between two signal directions and the method for
counting the disagreement patterns that candidate directions can realize
on a fixed collection of designs. For the minimax lower bound, the
authors directed Codex to develop an argument based on mutual information
and Fano's inequality to avoid the polynomial loss in the codebook size
\(n\) incurred by the initial counting argument.
The authors reviewed successive drafts and provided Codex with detailed
instructions for revising individual proof steps and clarifying the
presentation. Codex also generated the code used to produce Figure~\ref{fig:hexagon-vertex-arc}
and assisted with the literature search. The authors verified the
mathematical arguments, checked the citations against the original
sources, and take full responsibility for the content of the manuscript.

\bibliographystyle{unsrtnat}
\bibliography{refs}

\end{document}